\documentclass[journal]{IEEEtran}
\IEEEoverridecommandlockouts

\usepackage{cite}
\usepackage{amsmath,amssymb,amsfonts}
\usepackage{algorithmic}
\usepackage{graphicx}
\usepackage{textcomp}
\usepackage{xcolor}
\usepackage{algorithm}
\usepackage{subcaption}
\usepackage{makecell}
\usepackage{dblfloatfix}

\def\BibTeX{{\rm B\kern-.05em{\sc i\kern-.025em b}\kern-.08em
    T\kern-.1667em\lower.7ex\hbox{E}\kern-.125emX}}
\begin{document}

\title{3DCKMDiff: Efficient 3D CKM Construction for Low-Altitude Urban Environments via 2D Diffusion and Environmental Fine-Tuning\\
{
\thanks{
Part of this work was presented at the 2025 IEEE/CIC International Conference on Communications in China (ICCC
Workshops), Shanghai, China, in August 2025 [DOI: 10.1109/ICCCWorkshops67136.2025.11148205]\cite{b1}.

This work was supported by the National Natural Science Foundation of China under Grant 62571116, 
by the Mobile Information Networks-National Science and Technology Major Project under Grant 2025ZD1304500, 
and by the 2025 Yangtze River Delta Science and Technology Innovation Community Joint Research Project 
(Fundamental Research) under Grant 2025CSJZN01800. This research work is supported by the Big Data Computing Center of
Southeast University.

H. Rong, Y. Zeng, X. Xu, and C.-X. Wang are with the National Mobile Communication Research Laboratory, School of 
Information Science and Engineering, Southeast University, Nanjing 211189, China. Y. Zeng and C.-X. Wang are also
with Purple Mountain Laboratories, Nanjing 211111, China (e-mail: \{220241249, yong\_zeng, xiaolixu, chxwang\}@seu.edu.cn). \textit{(Corresponding author: Yong Zeng.)}

R. Li is with the College of Information Science and Engineering, Hohai University, Changzhou 213200, China and also with the National Mobile
Communication Research Laboratory, School of Information Science and Engineering, Southeast University, Nanjing 211189, China (e-mail: ruoguangli@hhu.edu.cn).

Y. Sun, J. Wang, and Z. Zhong are with China Information Technology Designing \& Consulting Institute Co., Ltd., Beijing 100048, China (e-mail: \{sunyt79, wangjl733, zhongzg3\}@chinaunicom.cn).

J. Xu is with the School of Science and Engineering, the Shenzhen Future Network of Intelligence Institute (FNii-Shenzhen), 
The Chinese University of Hong Kong (Shenzhen), Shenzhen 518172, China (e-mail: xujie@cuhk.edu.cn).
}
}
}

\author{
\IEEEauthorblockN{
Haotian Rong,
Yong Zeng, \IEEEmembership{Fellow,~IEEE},
Xiaoli Xu, \IEEEmembership{Member,~IEEE},\\
Ruoguang Li, \IEEEmembership{Senior Member,~IEEE},
Yutong Sun,
Jialin Wang,
Zhigang Zhong,\\
Jie Xu, \IEEEmembership{Fellow,~IEEE},
and Cheng-Xiang Wang, \IEEEmembership{Fellow,~IEEE}
}
\\

}

\date{}

\maketitle

\begin{abstract}
Channel knowledge map (CKM) is a promising technology to enable environment-aware low-altitude wireless networks, 
by providing location-specific channel priors in complex environments. 
However, constructing high-quality 3D CKMs for low-altitude applications remains challenging due to the 
complex spatial variations of wireless channels across different altitudes, limited channel observations, 
and the high computational complexity of 3D modeling.
To address these challenges, 
this paper proposes 3DCKMDiff, a 3D CKM construction method based on the 2D generative diffusion model. By learning the joint distribution of channel knowledge across 2D slices of different altitudes, 
the proposed method captures 3D channel priors. Beyond observation-based reconstruction, we further investigate how incomplete physical environment information can be exploited to enhance CKM generation. 
To this end, an environment-aware fine-tuning strategy is designed to incorporate incomplete physical environment information while preserving the channel priors learned by the pre-trained diffusion model, 
thereby improving reconstruction accuracy.  
Simulation results demonstrate that the proposed 3DCKMDiff achieves superior accuracy in both channel gain map and angle of arrival (AoA) map construction tasks, 
while substantially reducing the number of model parameters compared with the 3D U-Net models.
\end{abstract}

\section{Introduction} 
\IEEEPARstart{W}{ith} the growing interest in low-altitude economy (LAE), unmanned aerial vehicles (UAVs) have found a wide range of 
applications such as aerial inspection, logistics, emergency communications, and low-altitude transportation\cite{b2},\cite{b3}. However, the large-scale deployment of UAVs and the increasing complexity of 
low-altitude environments pose significant challenges to the safety, reliability, 
and efficiency of UAV operations, which heavily depend on robust wireless connectivity and 
accurate environmental awareness. Therefore, future sixth-generation (6G) mobile 
communication networks are expected to evolve from conventional two-dimensional (2D) plane to three-dimensional (3D) 
space, and transform from only providing communication services 
to integrating communication and environmental sensing in an intelligent manner\cite{b4},\cite{b5}.

One straightforward approach to achieving environment-aware 
communications is to leverage physical environment maps\cite{b6},\cite{b7}. 
This approach utilizes geometric information, 
such as urban maps and obstacle distribution maps, to characterize 
the physical structures of the target areas. However, physical environment maps (PEMs) 
solely describe the geometric features of the environment while failing to directly  
reflect the intrinsic characteristics of wireless channel propagation. 
To further acquire channel information in 
any specified environment, additional environmental material properties and complex computation such as ray tracing 
are required. This not only 
incurs substantial computational overhead but also limits the applicability of 
such approaches to real-time communication in dynamic environments.

To address the above limitations, the novel concept of channel knowledge map (CKM) was proposed in \cite{b8}. Unlike physical environment maps that primarily characterize spatial geometric structures, 
CKM aims to directly provide the location-specific channel knowledge for each given environment, including channel 
gain, angle of arrival/departure (AoA/AoD), and path delays.
By leveraging massive historical data, CKM reflects the intrinsic propagation characteristics of local wireless environments, 
thereby avoiding complex ray-tracing computations. This facilitates environment-aware communications and sensing and supports resource allocation and routing in low-altitude networks.\cite{b9,b10,b11,b12,b13,b14,b15,b16,b17,b18,b19,b20,b21}. 
For example, the authors in \cite{b10} proposed a novel clutter-suppression method that exploits a new type of CKM, namely the clutter angle map (CLAM). 
By exploiting the location-specific clutter angle information provided by CLAM, the proposed method effectively 
suppresses clutter and reduces its impact on sensing performance. The authors in \cite{b11} proposed an environment-aware millimeter wave 
alignment scheme based on the beam index map (BIM), which provides location-specific beam information to reduce the training overhead. 
The study \cite{b12} eliminates the common AOA errors in CKM-based communications caused by the unknown UE heading
to improve precoding performance. 
In \cite{b21}, the authors proposed a CKM-assisted routing scheme to reduce communication overhead and delay in low-altitude UAV networks. 
Meanwhile, recent work \cite{b22} investigated digital twin channel (DTC) technology to acquire wireless 
environmental priors and fuse them with real-time local channel state information (CSI) for full spatial-frequency-domain channel prediction. 
In addition, the authors in \cite{b23} introduced the concept of Synesthesia of 
Machines (SoM), which integrates multimodal sensing information, such as visual and radio-frequency (RF) information, 
into communication systems to enhance their perception and understanding of physical environments.

One important problem is how to efficiently construct CKM. Performing channel measurements at all spatial locations 
to directly obtain the complete CKM is generally impractical. Therefore, reconstructing the 
complete CKM from sparse observations is a critical challenge in CKM construction. 
Traditional CKM construction methods can be generally categorized into model-based approaches and spatial interpolation methods.
For example, the authors in \cite{b24} analyzed the required data volume for constructing channel gain map (CGM) 
using spatially sparse data based on the spatially correlated path loss model. On the other hand, spatial interpolation methods exploit the distance relationships 
among channel measurements to estimate channel knowledge at unobserved locations.
Unlike model-based approaches, these methods avoid the need for complex channel propagation modeling. 
Typical methods include Kriging interpolation \cite{b25}, k-nearest neighbors (KNN) interpolation \cite{b26}, and inverse distance weighting (IDW) \cite{b27}. 
However, conventional interpolation methods generally rely on local observations, making them difficult to adapt to complex 
and dynamic wireless propagation environments.

With the rapid development of artificial intelligence (AI), data-driven approaches for CKM construction have received growing attention\cite{b28,b29,b30,b31,b32,b33,b34,b35}. 
To satisfy the requirements of AI model training for large-scale and high-quality data, the study in \cite{b30} utilized 
the ray-tracing techniques provided by Wireless InSite and Sionna to generate high-fidelity channel data based on realistic 
physical environments. The generated channel data were further converted into images to construct the CKMImageNet dataset. 
The study in \cite{b31} proposed the RadioUNet framework, built on the U-Net architecture, 
which achieves CKM reconstruction by assuming the availability of physical environment maps and transmitter location information. 
As demonstrated in \cite{b32,b33,b34,b35}, conditional generative models, such as conditional diffusion models, conditional generative adversarial networks (cGANs), and conditional flow matching models, 
were employed to construct CKM by fusing sparse observations with physical environmental information.

Although 2D CKM construction methods have been extensively studied, CKM generated from terrestrial data 
cannot be directly applied to low-altitude scenarios. Compared with 2D CKM, 3D CKM should characterize channel variations along both horizontal 
and vertical dimensions. However, the additional spatial dimension significantly increases 
data dimensionality and construction complexity, leading to higher requirements for data storage and model learning capabilities. 
Moreover, collecting measurements at different heights and horizontal positions is more challenging, 
making data sparsity issue even more severe and further complicating 3D CKM construction. 

Similar to the 2D CKM construction, 
directly applying 3D spatial interpolation algorithms is the simplest approach for 3D CKM construction.
For instance, the authors in \cite{b36} employed 3D Kriging interpolation to construct the 3D CKM, where the interpolation weights were 
obtained by exploiting the spatial correlations in 3D space. Beyond interpolation-based methods, recent studies have explored AI-based approaches, 
which construct the 3D CKM by leveraging conditional generative models to learn the complex mapping relationship 
between channel characteristics and physical environments\cite{b37,b38,b39}. Specifically, the work in \cite{b37} proposed a 3D conditional 
diffusion model based on a U-Net architecture with 3D convolutional operations. By leveraging PEMs, 
height maps, and sparse measurements as conditional inputs, the model learns 3D wireless environment priors and achieves 
3D CKM completion. Furthermore, the authors in \cite{b38} utilized the 3D cGANs, 
incorporating base station location information as conditional inputs for 3D CKM generation. Different from directly modeling 3D data, 
the study in \cite{b39} adopted the 2D diffusion model to model CKM at different heights separately, 
while incorporating height information, physical environment maps, and other auxiliary conditions into the diffusion process 
for multi-height CKM construction.

Although the aforementioned methods achieve 3D CKM construction, several limitations remain. 
First, they generally rely on complete building height maps and accurate transmitter locations 
as prior knowledge, which are often difficult to obtain in low-altitude scenarios. 
Second, directly employing 3D models requires joint modeling of high-dimensional data, 
leading to high computational complexity and storage overhead. 
This is mainly attributed to the large number of parameters introduced by 3D convolutions. 
Moreover, while 2D model-based methods reduce computational costs, 
independently modeling different height slices limits their ability to capture correlations across different heights.

To address the above challenges, this paper proposes a 2D diffusion model-based 3D CKM construction framework, 
which reduces the dependence on physical environment information while preserving the ability to learn 3D priors with much fewer parameters. 
Specifically, the proposed method formulates 3D CKM construction as an inverse problem and employs a 2D 
diffusion model to learn the joint distribution of multiple 2D slices. Through random slice combinations across 
different altitudes during training, the proposed method extends the learned local priors to a global 3D prior. 
Furthermore, combined with the conditional sampling strategy, 
the proposed framework gradually generates CKM consistent with sparse observations, enabling efficient 3D CKM construction. 
Moreover, the proposed method incorporates incomplete environmental information by fine-tuning the pre-trained model, which has learned the underlying channel distribution\cite{b40},\cite{b41}, without requiring the entire network to be retrained. 
In this way, the model can leverage physical prior knowledge from specific scenarios to further improve the accuracy of CKM construction. 
The key contributions are summarized as follows:

\begin{itemize}
\item \textbf{Efficient 3D CKM construction framework via 2D diffusion}: We develop a 2D diffusion-based framework for 3D CKM construction, exploiting cross-height dependencies to effectively learn 3D channel distribution priors while reducing model complexity.
\item \textbf{Fine-tuning-based environmental information injection strategy}: We introduce a fine-tuning strategy to incorporate incomplete environmental information, which leverages scenario-specific physical priors to improve CKM reconstruction. 
\item \textbf{Comprehensive evaluation and superior reconstruction performance}: The proposed method is extensively evaluated on the constructed 
3D CKM dataset and compared with various advanced approaches, including 3D U-Net, 3D Diffusion, 2D Diffusion, 3D-Kriging and IDW. Experimental results demonstrate that the proposed 
method achieves superior CKM construction performance with a low parameter count of  \(62.90\) M, compared with \(171.98\) M for 3D U-Net and \(174.08\) M for 3D Diffusion.
\end{itemize}

\textit{Notation:} The paper uses bold uppercase letters and bold lowercase letters to denote matrices and vectors, respectively, 
while non-bold letters denote scalars. $\mathbb{R}^{M\times N}$ denotes the space of $M\times N$ real-valued matrices. 
$\mathbf{x}_{a:b}$ denotes the subvector of $\mathbf{x}$ containing elements from index $a$ to index $b$.
The matrix \(\mathbf{I}\) denotes the identity matrix of appropriate dimensions. $p(\cdot)$ denotes a probability density function, 
and \(\mathbb{E}[\cdot]\) denotes the expectation operator. The subscript $\theta$ indicates that a function or model is parameterized by the model parameters $\theta$.

The remainder of this paper is organized as follows. Section II introduces the system model and analyzes the rationale for applying generative AI to 3D CKM construction. 
In Section III, we introduce the fundamentals of denoising diffusion probabilistic models (DDPM). We then present the proposed 3DCKMDiff framework, including slice-block-based diffusion prior modeling, conditional reconstruction, and fine-tuning with incomplete building-map information. 
Section IV presents the experimental settings and numerical results, evaluating the proposed method in terms of CKM construction performance and model parameter efficiency. 
Section V concludes the paper.

\section{System Model}
This paper considers the construction of 3D low-altitude urban CKM based on sparse observations collected at different heights.
This is a relevant problem in many practical scenarios, where channel measurement is available only at sparse locations 
due to high measurement costs, terrain limitations, and privacy concerns. Therefore, the collected channel data 
are often incomplete.
The 3D CKM of the target area consists of $I$ 2D slices at different heights, where each 2D CKM is further discretized into $L \times W$ 
grids, and each grid contains the corresponding channel knowledge such as the channel gain.
The observation model is formulated as
\begin{equation}
\mathbf{y} = \mathbf{A} \mathbf{x}, \label{eq1}
\end{equation}
where \( \mathbf{y} \in \mathbb{R}^{I' L' W' \times 1} \) denotes the observed channel knowledge data,  $I'L'W'$ represents the total number of observations, 
with $I'L'W' \ll ILW$. \( \mathbf{A} \in \mathbb{R}^{I' L' W' \times ILW} \) is the observation matrix, with each row containing exactly one nonzero entry equal to 1, indicating the grid location in the complete 3D CKM corresponding to each observation. 
\( \mathbf{x} \in \mathbb{R}^{ILW \times 1} \) denotes the complete ground-truth 3D CKM.


\begin{figure}[t]
  \centering
  \includegraphics[trim=10 50 50 40, clip,width=0.5\textwidth, height=5cm]{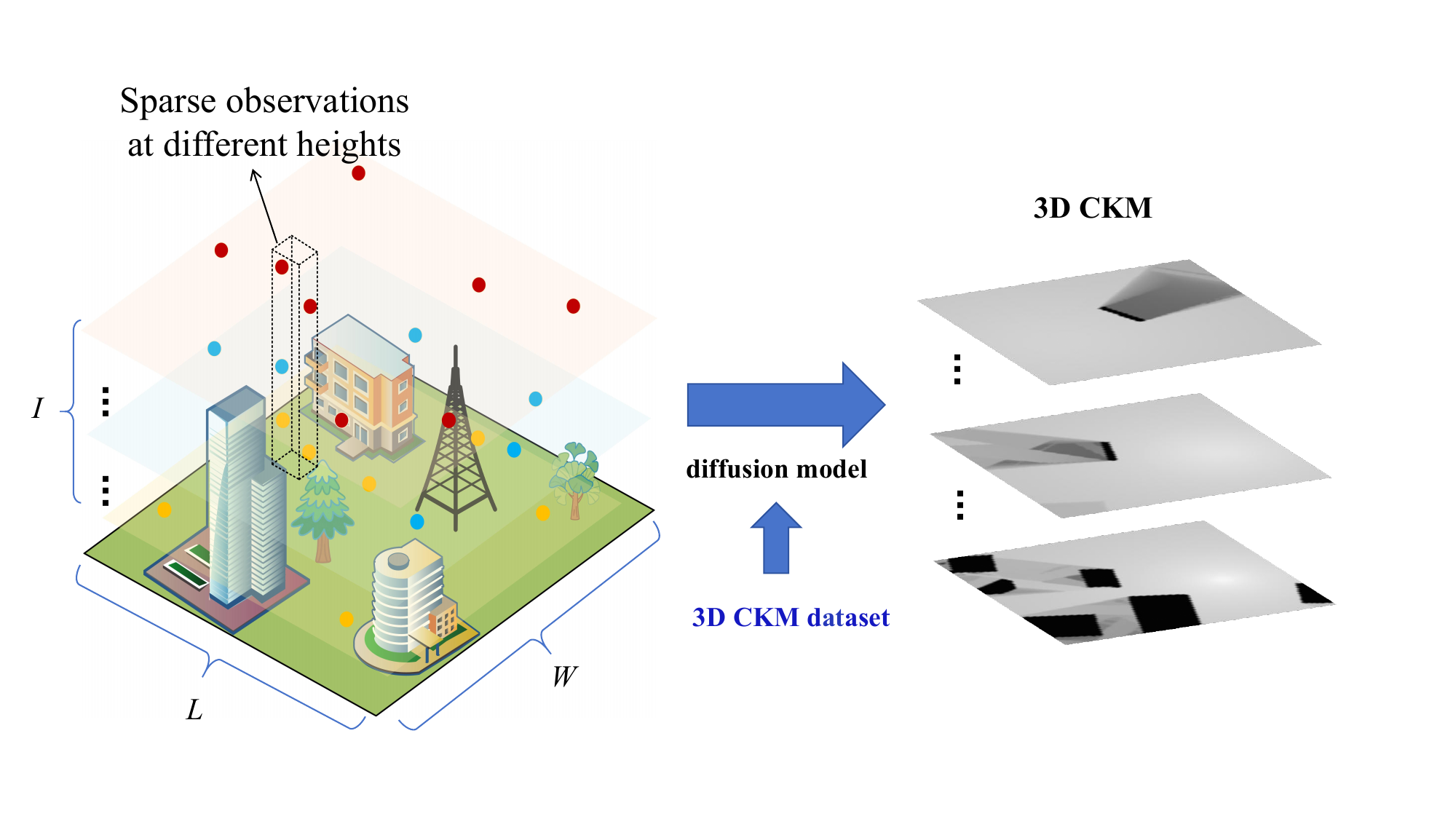} 
  \caption{3D CKM construction with sparsely observed data}  
  \label{fig:1} 
\end{figure}

As illustrated in Fig.~\ref{fig:1}, 3D CKM construction aims to recover the complete 3D CKM \( \mathbf{x} \) from the sparse observation \( \mathbf{y} \).
To address this issue, conventional interpolation algorithms, which are widely used to estimate missing data based on available 
observations, can be applied to 3D CKM construction. These methods assign different weights to the available observations when estimating the channel value at a target location. 
The interpolation formulation can be expressed as
\begin{equation}
\hat{x}=\sum_{i=1}^{N} w_i y_i,
\end{equation}
where $y_i$ denotes the observed value at grid \(i\), $\hat{x}$ represents the estimated value at the target location, and $w_i$ is 
the interpolation weight. $N$ denotes the number of observed neighboring points used for interpolation. Although interpolation methods are simple, they mainly 
determine interpolation weights based on spatial distances, making them suitable only for modeling simple spatial variations. In complex propagation 
environments with severe blockages and rapid channel fluctuations, such methods cannot accurately 
capture the underlying channel distribution.

The reconstruction of the complete CKM \( \mathbf{x} \) from the sparse observation \( \mathbf{y} \) can be formulated as an inverse problem. 
Due to the sparsity of practical observations, this problem is underdetermined, with infinitely many possible solutions. 
One effective approach to solving such inverse problems is the maximum a posteriori (MAP) estimation.
According to Bayes' theorem, the posterior probability can be expressed as
\begin{equation}
p(\mathbf{x}|\mathbf{y}) \propto p(\mathbf{x}) p(\mathbf{y}|\mathbf{x}),
\end{equation}
where \( p(\mathbf{x}) \) represents the prior distribution of channel knowledge in the 3D space, \( p(\mathbf{y}|\mathbf{x}) \) 
denotes the likelihood distribution associated with the observation process.
Therefore, the MAP method aims to estimate the CKM with the maximum posterior probability 
by incorporating the prior information of channel characteristics while satisfying the constraints imposed 
by the observed data. It can be formulated as
\begin{equation}
\hat{\mathbf{x}}_{MAP}=\arg\max_{\mathbf{x}}p(\mathbf{y}|\mathbf{x})p(\mathbf{x}).
\end{equation}

Compared with conventional interpolation methods, the MAP method can exploit prior statistical 
information of the channel knowledge and generally achieves superior reconstruction performance 
under sparse observation conditions.
However, the performance of MAP-based methods heavily relies on the accurate learning of the prior distribution
\( p(\mathbf{x}) \). Due to the complexity and variability of real wireless propagation environments, 
the true distribution of CKM is difficult to accurately characterize using explicit mathematical models. 

The emergence of generative AI offers a new framework for learning the underlying data distribution. 
Generative models can implicitly capture the complex distribution of wireless channels 
by learning from a large number of CKM samples. In this context, 
the generative model serves as a data-driven prior for the inverse problem, 
while the observation model provides measurement constraints for reconstruction. 
By jointly exploiting the learned prior and sparse observations, complete CKMs can be 
recovered while remaining consistent with the underlying channel distribution.

\section{Proposed 3D CKM Construction Framework With Diffusion Models}

\subsection{Fundamentals of Diffusion Models}\label{AA}

In many real-world applications, large amounts of data can be acquired through measurements or simulations, 
which can be regarded as samples drawn from an underlying data distribution. The fundamental objective of generative 
AI is to learn this unknown distribution from the available data and subsequently generate new samples 
that conform to the learned distribution. However, accurately learning complex data distributions from finite samples remains challenging. 
First, real-world data, particularly high-dimensional data such as images, often exhibit complex statistical characteristics that are difficult 
to describe explicitly using conventional probabilistic models. Second, a finite training dataset may not fully capture the underlying data distribution, limiting the generalization capability of learned models.
To address these challenges, various generative AI models have been developed, including GANs\cite{b42}, diffusion models, and flow matching models\cite{b43}. 
DDPM\cite{b44} is a representative type of generative AI model. Initially, DDPM was mainly applied to natural image generation tasks. 
Owing to its stable training and high-quality generation capability, it has been gradually extended to applications in medical imaging, 
speech, and video generation \cite{b45,b46,b47}.

DDPM mainly consists of a forward process and a reverse process. In the forward process, 
Gaussian noise is gradually added to the clean data. In the reverse process, 
DDPM starts from random noise and progressively removes the noise to reconstruct the original image. 
Through neural network training, DDPM learns to predict and remove noise, thereby gradually approximating the original data distribution.

\textbf{1) Forward process:} Starting from the clean data \(\mathbf{x}_0\), the model gradually adds noise over 
$T$ time steps, eventually transforming the clean data into random Gaussian noise. The noise addition process can be expressed as 
\begin{equation}
q(\mathbf{x}_t | \mathbf{x}_{t-1}) = \mathcal{N}\left(\mathbf{x}_t; \sqrt{1 - \beta_t} \mathbf{x}_{t-1}, \beta_t \mathbf{I}\right), \label{eq2}
\end{equation}
where $q(\mathbf{x}_t|\mathbf{x}_{t-1})$ denotes the conditional transition distribution of the forward diffusion process, \(\mathbf{x}_t\) denotes the data after adding noise for \(t\) time steps, and \(\beta_t\) controls the amount of noise added at each step. $\mathcal{N}(\cdot)$ is a normal distribution with mean $\sqrt{1-\beta_t}\mathbf{x}_{t-1}$ and variance $\beta_t\mathbf{I}$.
By recursively combining the Gaussian transitions in the forward diffusion process, the expression of the original 
data \(\mathbf{x}_0\) after \(t\) noise addition steps can be derived as
\begin{equation}
q(\mathbf{x}_t | \mathbf{x}_0) = \mathcal{N}\left(\mathbf{x}_t; \sqrt{\bar{\alpha}_t} \mathbf{x}_0, (1 - \bar{\alpha}_t) \mathbf{I}\right), \label{eq3}
\end{equation}
where \(\bar{\alpha}_t = \prod_{i=1}^{t} \alpha_i\) and \(\alpha_t = 1 - \beta_t\).

The posterior distribution of \(q(\mathbf{x}_{t-1} | \mathbf{x}_{t},\mathbf{x}_0)\) can be derived as follows using the Bayes' theorem
\begin{equation}
q(\mathbf{x}_{t-1}\mid \mathbf{x}_t,\mathbf{x}_0)
=
\frac{
q(\mathbf{x}_t\mid \mathbf{x}_{t-1},\mathbf{x}_0)
q(\mathbf{x}_{t-1}\mid \mathbf{x}_0)
}{
q(\mathbf{x}_t\mid \mathbf{x}_0)
}.
\end{equation}
According to the Markov property of the forward diffusion process, we have $q(\mathbf{x}_t | \mathbf{x}_{t-1}, \mathbf{x}_0)
= q(\mathbf{x}_t | \mathbf{x}_{t-1})$. Moreover, $q(\mathbf{x}_t|\mathbf{x}_{t-1})$, $q(\mathbf{x}_{t-1} | \mathbf{x}_0)$, and $q(\mathbf{x}_t \mid \mathbf{x}_0)$ 
all follow Gaussian distributions. Therefore, the posterior \(q(\mathbf{x}_{t-1} | \mathbf{x}_{t},\mathbf{x}_0)\) is also Gaussian, with the mean $\tilde{\mu}_t$ and variance $\tilde{\beta}_t$ given as

\begin{equation}
\tilde{\mu}_t(\mathbf{x}_t,\mathbf{x}_0)
=
\frac{\sqrt{\bar{\alpha}_{t-1}}\beta_t}{1-\bar{\alpha}_t}\mathbf{x}_0
+
\frac{\sqrt{\alpha_t}(1-\bar{\alpha}_{t-1})}{1-\bar{\alpha}_t}\mathbf{x}_t,
\end{equation}
\begin{equation}
\tilde{\beta}_t=
\frac{1-\bar{\alpha}_{t-1}}
{1-\bar{\alpha}_t}
\beta_t.
\end{equation}

\textbf{2) Reverse process:} In the reverse process, the model learns the reverse conditional 
distribution and gradually removes noise to recover the original data. The one-step denoising process is formulated as
\begin{equation}
p_\theta(\mathbf{x}_{t-1} | \mathbf{x}_t) = \mathcal{N}\left(\mathbf{x}_{t-1}; \boldsymbol{\mu}_\theta(\mathbf{x}_t, t), \boldsymbol{\Sigma}_\theta(\mathbf{x}_t, t)\right). \label{eq4}
\end{equation}
Here, \(\boldsymbol{\mu}_\theta\) and \(\boldsymbol{\Sigma}_\theta\) are the mean and covariance learned by the neural network. 
According to \cite{b44}, the likelihood of the generated distribution \(p_\theta(\mathbf{x}_{0})\) can be maximized by minimizing the Kullback–Leibler (KL) divergence 
between the real and learned reverse processes. Thus, the training objective is given by
\begin{equation}
D_{KL}\left(q(\mathbf{x}_{t-1}|\mathbf{x}_t,\mathbf{x}_0)
\parallel
p_{\theta}(\mathbf{x}_{t-1}|\mathbf{x}_t)\right).
\end{equation}
This optimization objective encourages the model to learn a mean and a variance that closely match those of the true reverse process. 
Following \cite{b44}, the variance of the reverse process is fixed according to the noise schedule, and the mean function is parameterized as
\begin{equation}
\mu_{\theta}(\mathbf{x}_t,t)
=
\frac{1}{\sqrt{\alpha_t}}
\left(
\mathbf{x}_t-\frac{\beta_t}{\sqrt{1-\bar{\alpha}_t}}
\epsilon_{\theta}(\mathbf{x}_t,t)
\right).
\end{equation}
Therefore, the original KL divergence optimization objective can be further simplified to the noise prediction loss function
\begin{equation}
\mathcal{L} = \mathbb{E}_{t, \mathbf{x}_0, \boldsymbol{\epsilon}} \left[ \left\| \boldsymbol{\epsilon} - \boldsymbol{\epsilon}_\theta(\mathbf{x}_t, t) \right\|^2 \right], \label{eq5}
\end{equation}
where \(\boldsymbol{\epsilon}\) is the noise added from \(\mathbf{x}_0\) to \(\mathbf{x}_t\), and \(\boldsymbol{\epsilon}_\theta\) is the noise predicted by the neural network.

After the model is trained, data are progressively generated from random noise. 
Specifically, random noise is first sampled from a standard Gaussian distribution as the initial state $\mathbf{x}_T$. 
Subsequently, the reverse denoising process is performed step by step. 
At each time step, the trained noise prediction network $\boldsymbol{\epsilon}_\theta(\mathbf{x}_t,t)$ estimates the noise contained in the current sample. 
Each sampling step can be expressed as
\begin{equation}
\mathbf{x}_{t-1}
=
\boldsymbol{\mu}_{\theta}(\mathbf{x}_t,t)
+
\sqrt{\tilde{\beta}_t}\,\mathbf{z},
\end{equation}
where $\mathbf{z}\sim\mathcal{N}(0,\mathbf{I})$ denotes random noise sampled from the Gaussian distribution. 
After multiple iterations of denoising, the final generated sample is obtained. 
However, standard DDPM requires a large number of reverse sampling steps, 
resulting in considerable computational overhead. To improve sampling efficiency, 
subsequent studies \cite{b48} proposed denoising diffusion implicit models (DDIM), which construct a 
non-Markovian reverse generation process. This enables the model to use fewer sampling steps while maintaining good generation quality.

\subsection{2D Diffusion-Based 3D Prior Learning}
A 3D CKM consists of multiple CKM slices at different altitudes, whose channel characteristics exhibit significant correlations along the vertical dimension. 
Therefore, constructing a complete 3D CKM requires not only preserving the structures within individual horizontal slices but also effectively capturing the cross-height correlations. 
3D convolutional networks can jointly extract spatial features across three dimensions to model these correlations.
However, their computational complexity and memory requirements increase substantially with network depth, making it challenging 
to achieve an effective balance between 3D spatial modeling capability and computational efficiency. 
To address this issue, this paper adopts the DiffusionBlend\cite{b49} method to extend the 2D diffusion model to 3D CKM construction. 
Different from DDPM, which is trained on individual 2D slices independently, DiffusionBlend partitions the entire 3D data into 
multiple 3D blocks composed of different slices, and uses a 2D diffusion model to learn the joint distribution of these slices. 
By introducing diverse partition strategies and positional encoding, the network learns the overall 3D prior from slice blocks.

\begin{figure}[!t]
    \centering

    \begin{subfigure}{0.95\columnwidth}
        \centering
        \includegraphics[trim=5 30 5 30,width=\columnwidth]{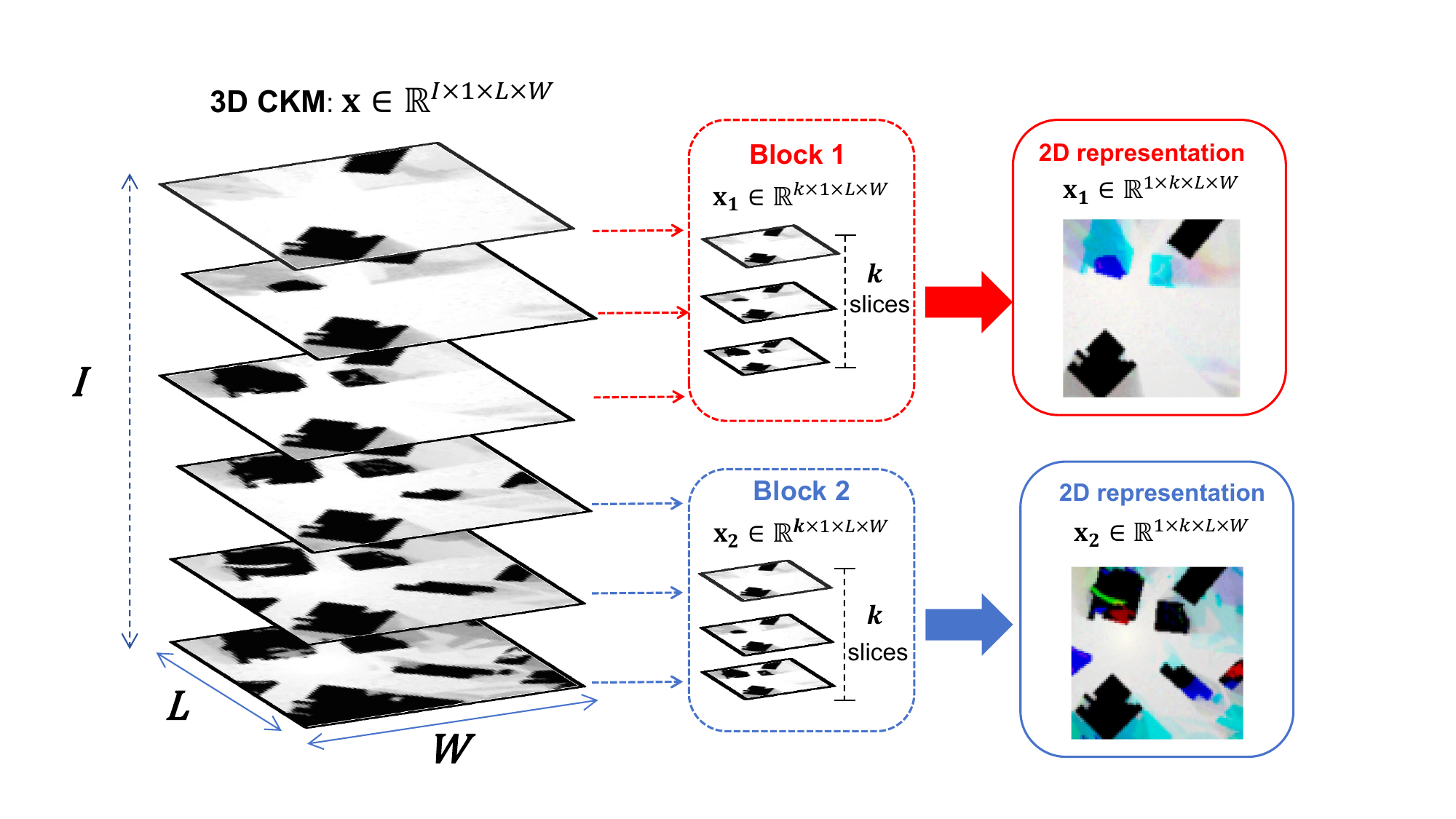}
        \caption{}
    \end{subfigure}

    \vspace{2mm}

    \begin{subfigure}{0.95\columnwidth}
        \centering
        \includegraphics[trim=5 30 5 30, width=\columnwidth]{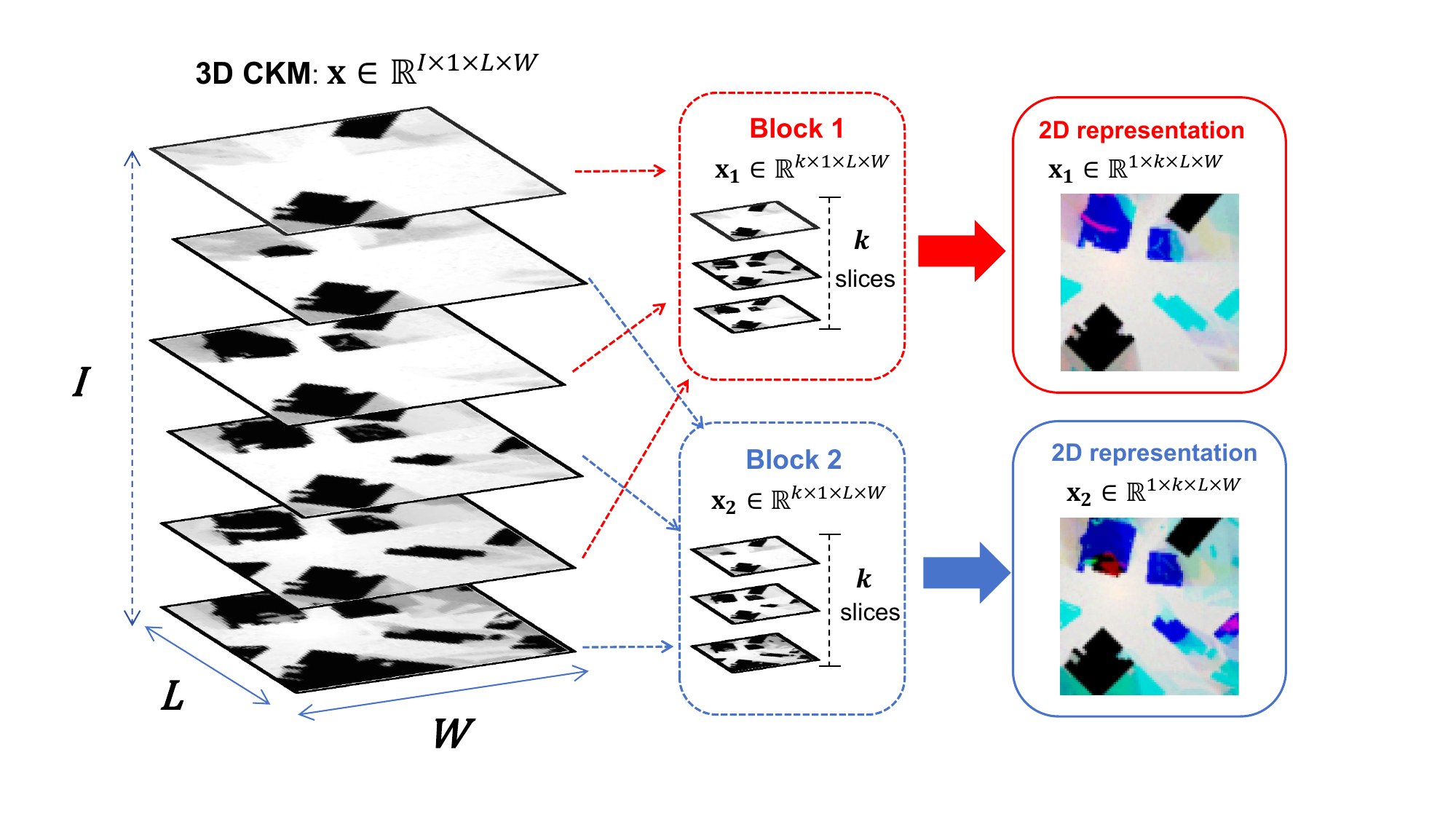}
        \caption{}
    \end{subfigure}

    \caption{Illustration of two slice partitioning strategies for 3D CKM construction, where (a) and (b) represent the partitioning strategies with PE=1 and PE=2, respectively.}
    \label{fig:2}
\end{figure}

In this paper, a 3D CKM is partitioned into multiple 3D blocks composed of 2D CKM from different heights. 
The prior distribution of the 3D CKM \(\mathbf{x}\) can be approximated as
\begin{equation}
p(\mathbf{x}) = \frac{\prod_{i=1}^{I/k} p\left(\mathbf{x}_{(i-1)H+1 :\; iH}\right)}{Z}, 
\end{equation}
where \(  k \) denotes the number of slices contained in each slice block, \( H =   kLW \) represents \(  k \) slices at different heights, and \( Z \) is a normalized constant. 
This product-form approximation decomposes the 3D CKM prior into multiple slice-block priors, facilitating efficient prior learning using a 2D diffusion network. However, this approximation may not fully capture the signal propagation relationships among different slice blocks. 
To better learn the global 3D CKM prior, multiple slice partitioning strategies are therefore employed during training, as illustrated in Fig.~\ref{fig:2}.
Specifically, slice blocks are constructed through uniform interval sampling and adjacent slice aggregation. 
The adjacent-slice strategy preserves the local continuity of channel characteristics along the vertical dimension, 
while the interval-based sampling strategy models longer-range correlations between different heights, allowing the model to learn complementary features across different altitude levels.
Accordingly, at each training iteration, a slice partitioning strategy is randomly selected to partition the 3D CKM. 
By concatenating 2D slices along the channel dimension, 3D slice blocks 
are constructed and fed into the 2D diffusion network. The loss function is formulated as
\begin{equation}
L = \sum_{i=1}^{r} \mathbb{E}_{t, \mathbf{x}_0, \boldsymbol{\epsilon}} \left[
\left\| \boldsymbol{\epsilon}_i - \boldsymbol{\epsilon}_{\theta, i}(\mathbf{x}_{ti}, t) \right\|^2
\right],
\end{equation}
where $\boldsymbol{\epsilon}_i \in \mathbb{R}^{kLW \times  1}$ denotes the noise added to the \( i \)-th 3D patch, and \( r= I/k  \) represents the number of slice blocks. 
$\mathbf{x}_{ti}$ denotes the noisy sample of the $i$-th slice block at diffusion timestep $t$. 
This is equivalent to randomly selecting a 3D block in each training iteration 
and optimizing the model based only on the slices within \( \mathbf{x}_i \).
Furthermore, to differentiate between different slicing strategies 
and provide height information to the 2D diffusion model, relative altitude distance between slices in each 3D slice block is 
encoded as the positional encoding (PE) and introduced into the network as a conditional input.
The positional encoding module follows the same structure as the timestep \( t \) embedding module, 
which consists of a sinusoidal positional embedding layer and fully connected layers. 
Accordingly, the loss function can be formulated as
\begin{equation}
L =
\mathbb{E}_{t, \mathbf{x}_0, \boldsymbol{\epsilon}}
\left[
\left\|
\boldsymbol{\epsilon}_i
-
\boldsymbol{\epsilon}_{\theta,i}(\mathbf{x}_{ti}, t,p_i)
\right\|^2
\right],
\end{equation}
where \(p_i\) denotes the positional encoding of the \( i \)-th slice block.

The overall training procedure is summarized in Algorithm~\ref{alg:ckm-training}. 
By combining diverse slice partitioning strategies with relative positional encoding, 
the proposed 3DCKMDiff enables the 2D diffusion model to learn effective 3D channel priors.

\begin{figure}[t]
    \centering

    \begin{subfigure}{\columnwidth}
        \centering
        \includegraphics[trim=0 100 0 100, clip,width=0.95\columnwidth]{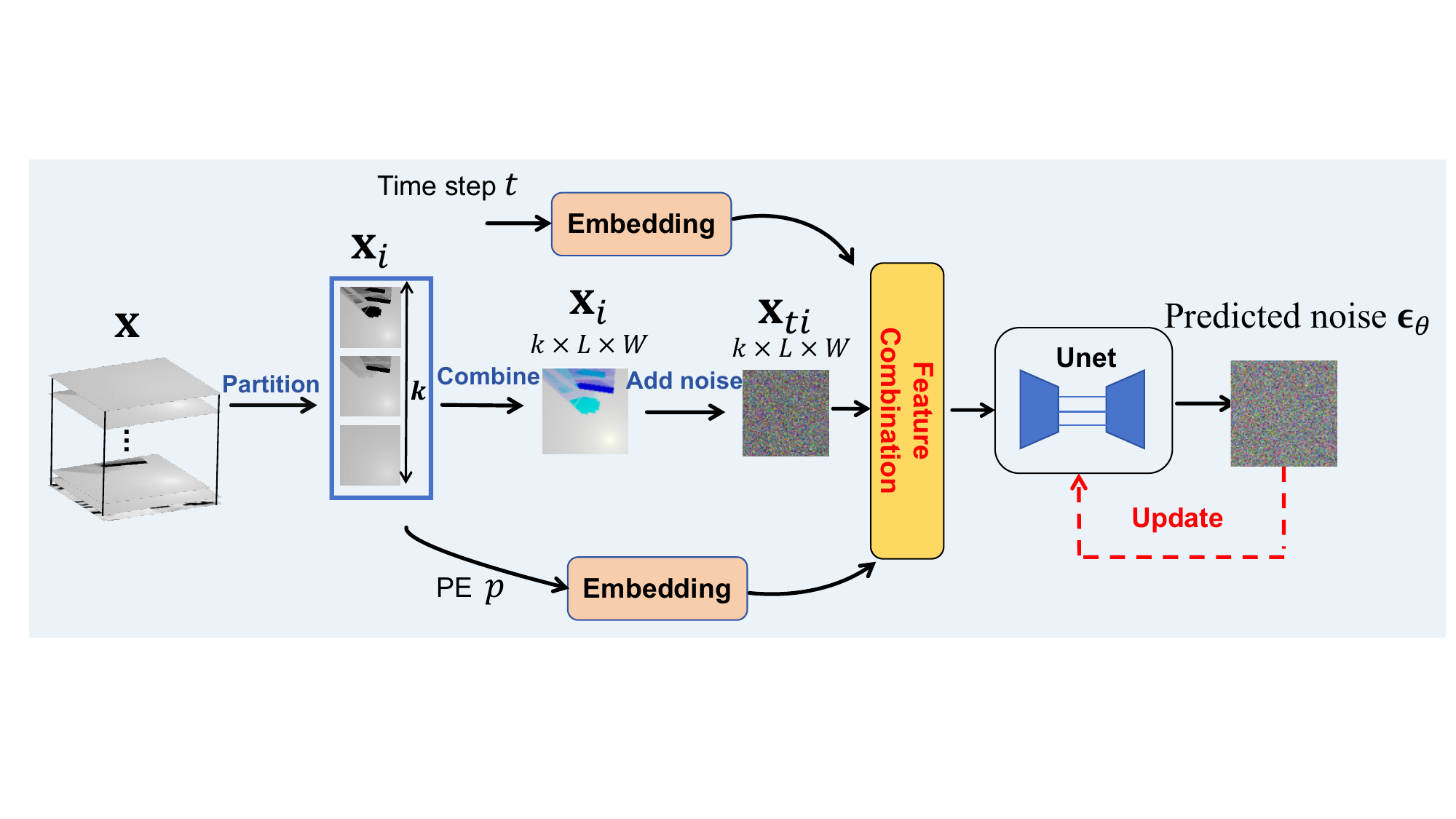}
        \caption{Training phase}
        \label{fig:3a}
    \end{subfigure}

    \vspace{2mm}

    \begin{subfigure}{\columnwidth}
        \centering
        \includegraphics[trim=50 100 50 20, width=0.95\columnwidth]{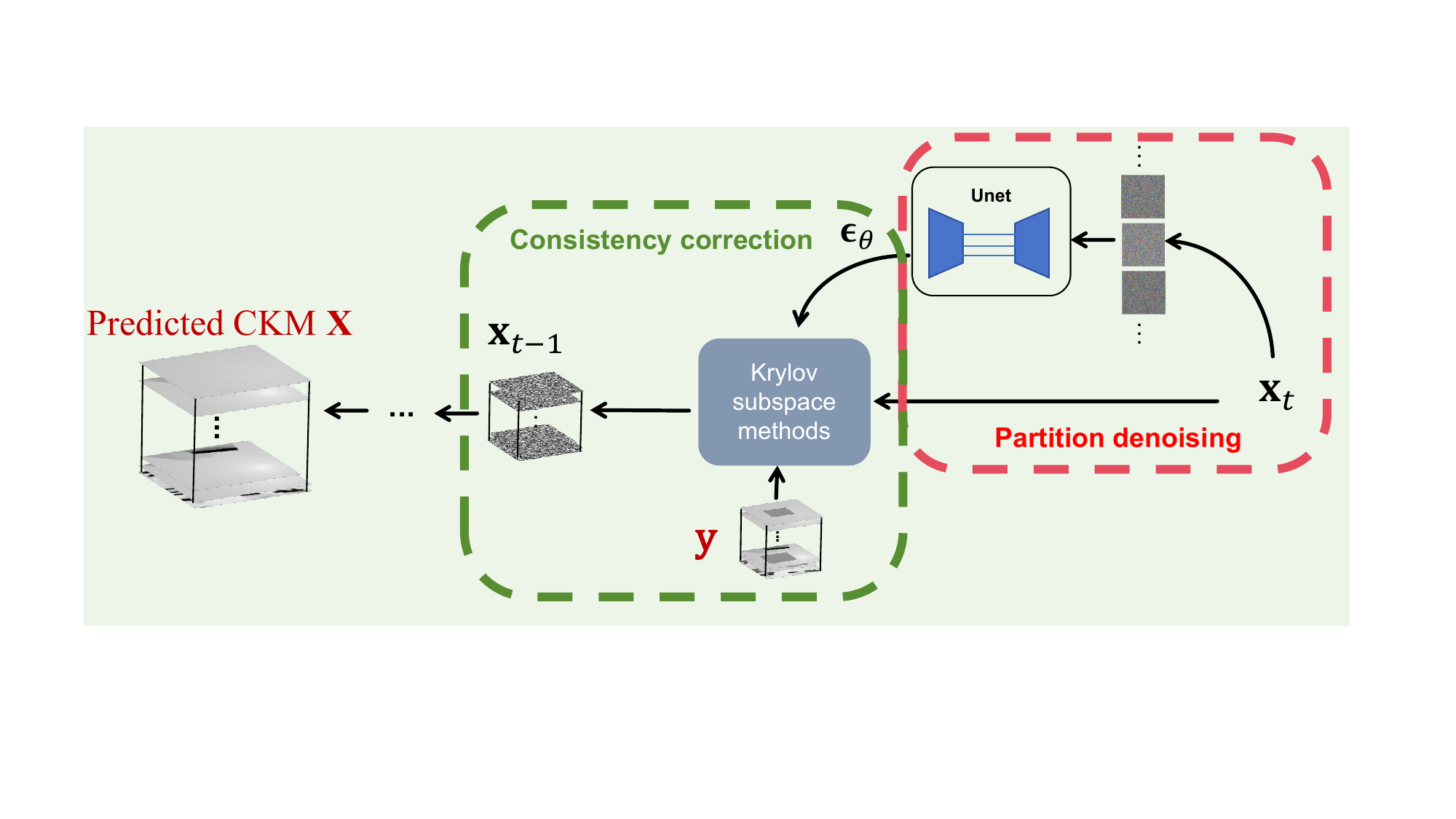}
        \caption{Sampling phase}
        \label{fig:3b}
    \end{subfigure}

    \caption{Overview of the training and sampling procedures of 3D CKM construction}
    \label{fig:3}
\end{figure}

\subsection{Observation-Guided 3D CKM Construction}
To reconstruct the complete 3D CKM from sparse observations, the reverse diffusion process is iteratively performed 
under the constraints imposed by the available observations. 
At each denoising step, the current noisy 3D sample is partitioned using one of the slicing strategies adopted during training, 
and the corresponding positional encoding \(p_i\) is calculated. The obtained slice blocks are subsequently input into 
the 2D diffusion model for denoising.

After denoising, the Krylov subspace method \cite{b50} is introduced to further improve the consistency between 
the generated results and the observed channel knowledge data. 
The Krylov subspace method is a classical technique for solving large-scale inverse problems. 
It obtains an approximate solution by minimizing the residual in the projected subspace. 
This combination allows the diffusion model to provide a high-quality initial estimate based on the learned CKM prior, while the Krylov subspace algorithm further adjusts the estimate toward a solution consistent with the available observations. 
During the sampling process at step  \( t \), the Tweedie formula \cite{b51} is first used to estimate the original data 
\( \hat{\mathbf{x}}_0 = \mathbb{E}(\mathbf{x}_0 | \mathbf{x}_t) \) from the current denoised result.
The estimated result is then used as the initial estimate for the conjugate gradient (CG) algorithm, which is a classical Krylov subspace method. 
The CG algorithm iteratively refines the initial estimate $\hat{\mathbf{x}}_0$ for $M$ iterations to obtain an approximate solution that satisfies the observation constraint 
$\mathbf{y}=\mathbf{A}\mathbf{x}$. The data consistency correction process is formulated as

\begin{equation}
\hat{\mathbf{x}}_t' = \text{CG}(\mathbf{A}, \mathbf{y}, \hat{\mathbf{x}}_0, M).\label{eq17}
\end{equation}

By introducing the Krylov subspace method, the observation conditions do not need to be  
input into the network during training. Instead, data consistency is enforced in the reverse sampling process, 
thereby effectively integrating the data prior learned by the diffusion 
model with the available observation information. In addition, the DDIM sampling strategy \cite{b48} is adopted to reduce the sampling time while maintaining the reconstruction quality. 
The detailed sampling process is summarized in Algorithm ~\ref{alg:ckm-sampling}.

Overall, the proposed framework for 3D CKM construction is illustrated in Fig.~\ref{fig:3}. 
The model learns the 3D CKM prior from multi-height slice blocks in the training stage, while during sampling phase, the learned prior is combined with sparse observations through Krylov-based data consistency correction to progressively reconstruct the complete 3D CKM. 
The partitioning of 3D data into multiple 3D blocks effectively reduces the input dimensionality. Furthermore, the 2D network architecture avoids computationally intensive 3D convolutions, 
thereby significantly decreasing the number of model parameters. Meanwhile, the introduction of diverse slice partition 
strategies and the positional encoding module enables the model to learn the characteristics of 3D wireless environments, 
achieving efficient and accurate construction of 3D CKM.

\begin{algorithm}[!t]
\caption{The training procedure for 3D CKM construction}
\label{alg:ckm-training}
\begin{algorithmic}[1]
\REQUIRE 3D CKM dataset $\mathbf{x}$ from some underlying but unknown distribution $p(x)$, number of iterations $N$, diffusion steps $T$
\FOR{n = 1 to N}
    \STATE Select $t \sim \text{Uniform}[1, T]$
    \STATE Select $\mathbf{x} \sim p(\mathbf{x})$
    \STATE Randomly select a partitioning method
    \STATE Randomly choose one slice block $\mathbf{x}_i$ 
    \STATE Compute relative positional encoding (PE) $p_i$
    \STATE Compute the noisy input at timestep $t$: \\
    \hspace{1em}
    $\mathbf{x}_{ti} = \sqrt{\bar{\alpha}_t} \mathbf{x}_i + \sqrt{1 - \bar{\alpha}_t} \boldsymbol{\epsilon_i}$
    \STATE Take gradient descent step on loss: \\
    \hspace{1em} $\nabla_{\theta} \left\|  \boldsymbol{\epsilon_i} - \boldsymbol{\epsilon}_{\theta}(\mathbf{x}_{ti}, t, p_i) \right\|^2$

\ENDFOR
\RETURN $\theta$
\end{algorithmic}
\end{algorithm}

\begin{algorithm}[!t]
\caption{The sampling procedure for 3D CKM construction}
\label{alg:ckm-sampling}
\begin{algorithmic}[1]
\REQUIRE Forward model $\mathbf{A}$, measurement $\mathbf{y}$, number of sampling steps $T$, number of CG iterations $M$
\STATE Initialize $\mathbf{x}_T \sim \mathcal{N}(0, \sigma_T^2 \mathbf{I})$
\FOR{$t = T$ to $1$}
    \STATE Randomly select a partitioning method
    \FOR{each patch $\mathbf{x}_{ti}$}
       \STATE  Compute  $\hat{\boldsymbol{\epsilon}} = \boldsymbol{\epsilon}_{\theta}(\mathbf{x}_{ti}, t, p_i)$
    \ENDFOR
    \STATE Estimate clean data using Tweedie's formula: $\hat{\mathbf{x}}_0 = \mathbb{E}[\mathbf{x}_0 | \mathbf{x}_t]$
    \STATE Obtain a data-consistent solution: \\
    \hspace{1em}
    $\hat{\mathbf{x}}_t' = \text{CG}(\mathbf{A}, \mathbf{y}, \hat{\mathbf{x}}_0,M)$
    \STATE Sample $\mathbf{x}_{t-1}$ using $\hat{\mathbf{x}}_t'$ and the predicted noise $\hat{\boldsymbol{\epsilon}}$ via DDIM sampling
\ENDFOR
\RETURN $\mathbf{x_0}$
\end{algorithmic}
\end{algorithm}

\subsection{Conditional Fine-Tuning with Incomplete Building Maps}
\begin{figure}[!t]
    \centering

    \begin{subfigure}{\columnwidth}
        \centering
        \includegraphics[
            width=\columnwidth,
            trim=100 40 60 50,
            clip
        ]{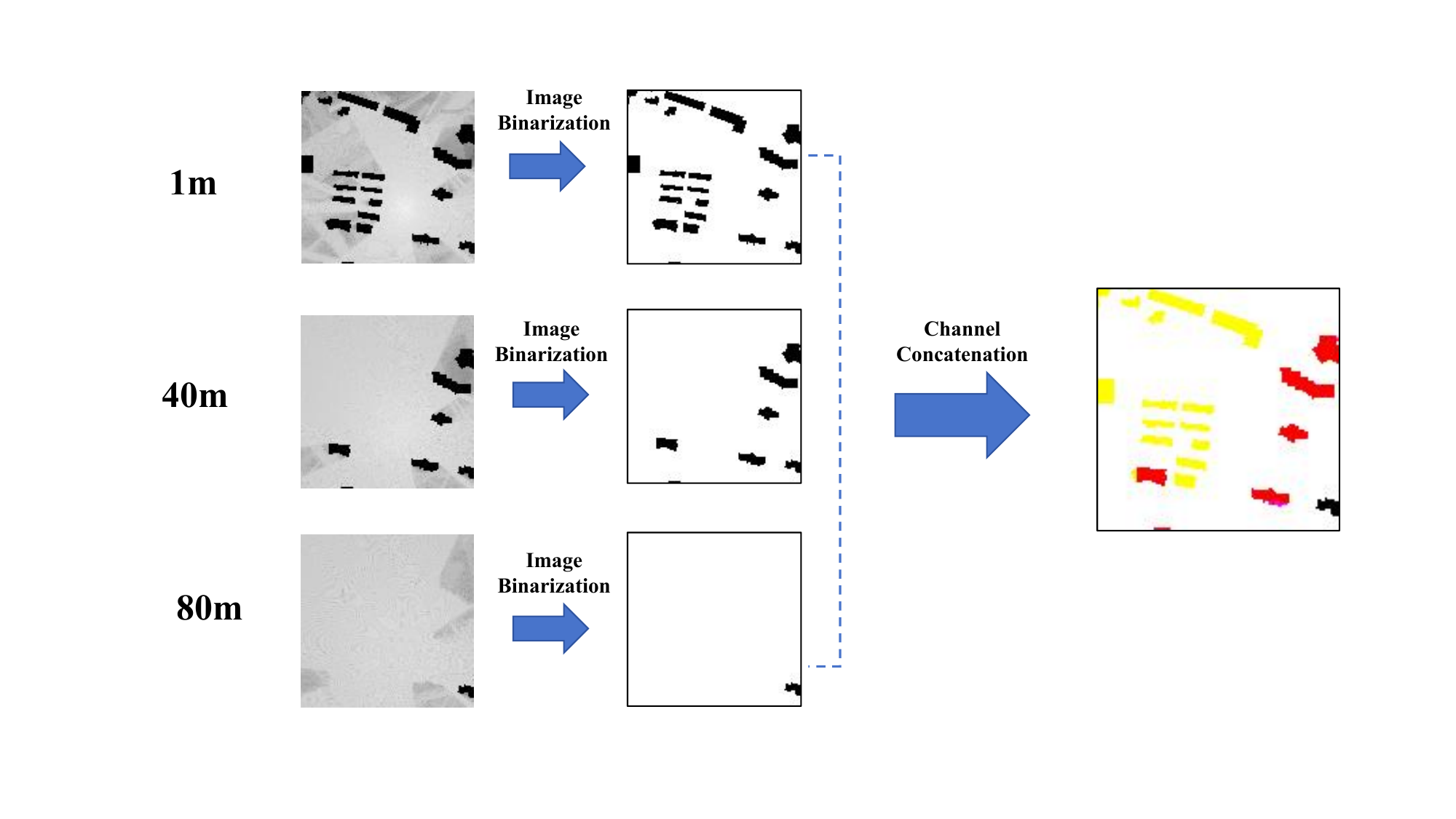}
        \caption{Complete building map extraction}
        \label{fig:4a}
    \end{subfigure}

    \vspace{2mm}

    \begin{subfigure}{\columnwidth}
        \centering
        \includegraphics[
            width=\columnwidth,
            trim=40 40 10 50,
            clip
        ]{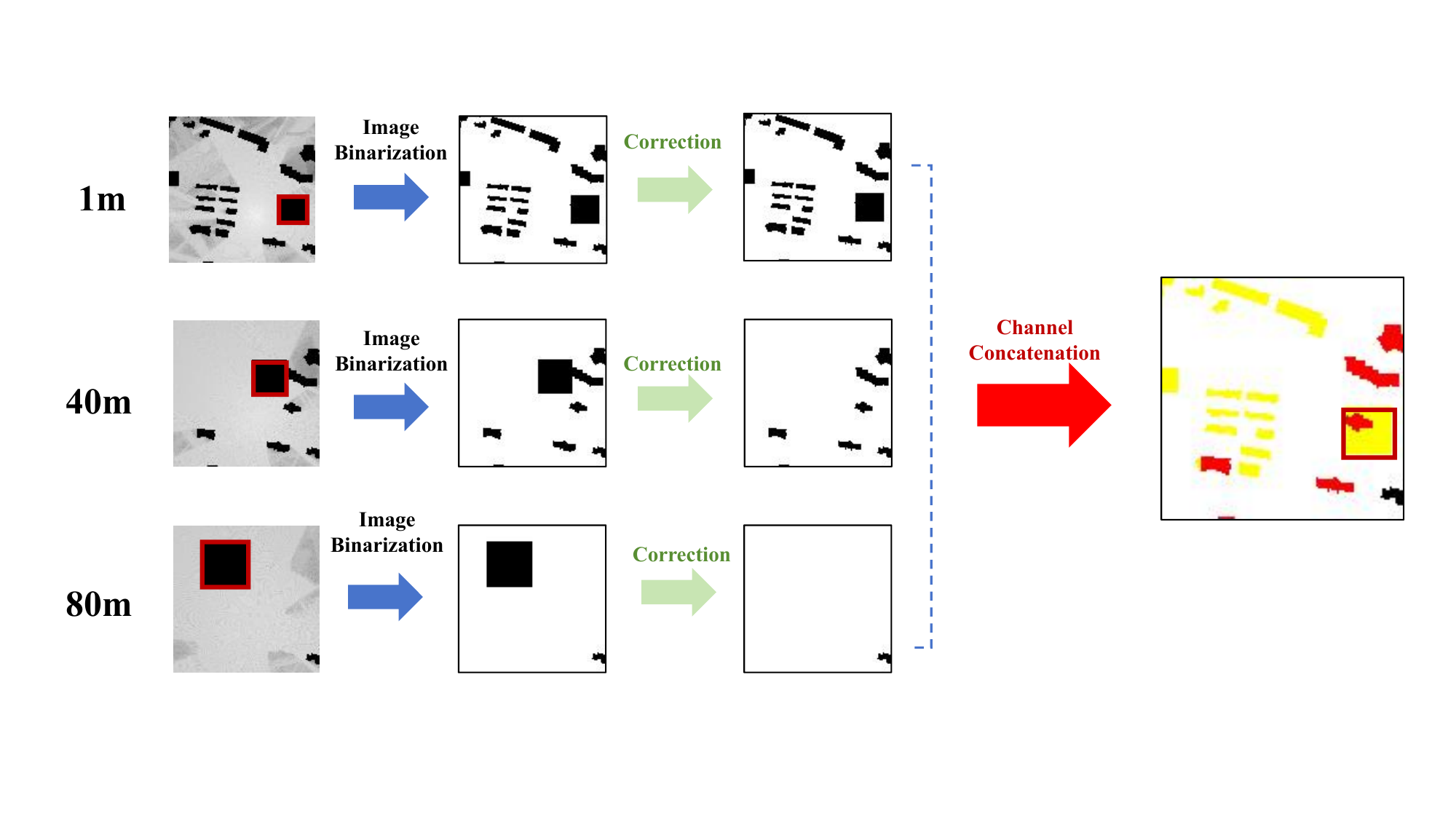}
        \caption{Incomplete building map extraction and refinement}
        \label{fig:4b}
    \end{subfigure}

    \caption{Procedure of building map extraction, illustrating the extraction of complete building maps 
    in (a) and the extraction and refinement of incomplete building maps in (b).}
    \label{fig:4}
\end{figure}

The propagation characteristics of signals in practical 3D environments are highly complex. Relying solely on sparse observations 
from a single modality is usually insufficient to fully characterize the environmental properties. Therefore, this paper further explores 3D 
CKM construction with the assistance of incomplete building maps. As shown in Fig.~\ref{fig:4}, the pure 
black regions in the CKM at different heights correspond to unobserved areas or building regions. Accordingly, we adopt the image 
binarization method to extract incomplete environmental maps from the CKM. Specifically, each 2D CKM slice 
is binarized by preserving the black regions as building areas and converting the remaining regions into white, thereby 
achieving effective building segmentation and providing the model with environmental prior information.

Since CKM slices at different heights represent the same physical environment, spatial consistency exists among different height layers. 
Based on this characteristic, we utilize environmental information across different height layers for joint refinement to 
improve the completeness of the incomplete physical environment maps.
Specifically, considering that buildings usually have continuous vertical structures, if no building exists at 
a certain location in a lower-height layer, no building should exist at the corresponding location in higher-height layers. 
Therefore, we progressively refine the environmental maps from lower to higher altitude layers and finally concatenate 
the environment maps of all height layers along the channel dimension. During training, random masks with different sizes are 
applied to the complete CKMs to simulate incomplete observations in practical scenarios. 
The corresponding incomplete building maps are then extracted from the masked CKMs. 
For each training iteration, the environmental map corresponding to the selected slice block 
is fed into the model.

\begin{figure*}
  \centering
  \includegraphics[trim=5 30 30 5,clip,width=0.8\textwidth]{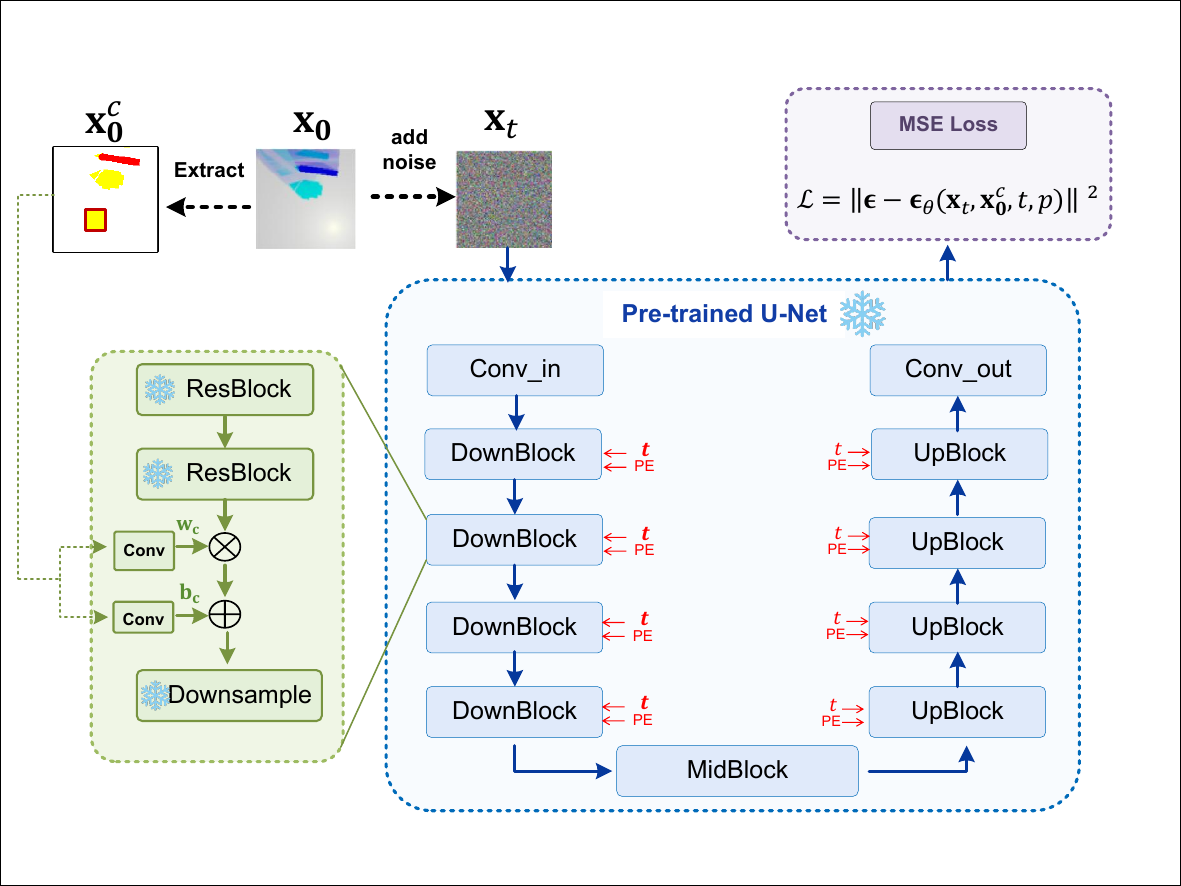}
  \caption{Overall architecture of the fine-tuning framework for 3D CKM construction }
  \label{fig:5}
\end{figure*}

When using the incomplete building maps as conditional information, the proposed method does 
not require retraining the entire network. 
Instead, the environmental conditions are effectively injected into the pretrained U-Net through fine-tuning, 
following a method similar to ControlNet \cite{b40},\cite{b41}.
The overall network architecture is illustrated in Fig.~\ref{fig:5}. 
The incomplete environmental map is first fed into the input module to extract the corresponding feature 
representation. The extracted features are then transformed into condition features aligned with the U-Net 
feature space through downsampling convolutions. In each downsampling and upsampling module, the incomplete 
environmental features are processed by zero-initialized convolution layers to generate the scaling coefficient $w_c$
and bias term $b_c$. Let $h$ denote the original feature representation. After passing through two residual blocks,  
$h$ is linearly transformed using $w_c$ and $b_c$, enabling effective incorporation of environmental condition information 
into the feature representation. The parameters of the pretrained U-Net backbone are frozen, and 
only the newly added condition injection modules are optimized.

This design also provides a general and extensible framework for adapting the pretrained diffusion model to different downstream CKM construction tasks. 
Once the backbone has learned general channel priors from large-scale CKM data, different types of physical environmental information, such as 
building height maps, transmitter locations, or other available physical information, can be incorporated as conditional inputs through 
task-specific condition injection modules during fine-tuning, without modifying the pretrained backbone. In this way, the same pretrained 
model can be efficiently adapted to different downstream tasks by fine-tuning only the corresponding condition modules, 
avoiding the need to retrain the entire generative model for each task.

\section{Numerical Results}
In this section, we first introduce the constructed 3D CKM dataset and describe the simulation parameter settings. 
We then describe the training details, baseline methods, and evaluation metrics. Moreover, 
by comparing with benchmark methods, the performance of the proposed method is evaluated on channel 
gain map and channel angle completion tasks, demonstrating its effectiveness.

\subsection{3D CKM Dataset}
To train and evaluate the proposed algorithm, a 3D CKM dataset is constructed by extending the CKMImageNet\cite{b30} dataset into 
the 3D space. By leveraging the ray-tracing techniques provided by Sionna and Wireless InSite, 
we obtain channel knowledge data based on realistic physical environments.
Specifically, the 3D physical environment of the target area is first constructed using tools such as OpenStreetMap 
and Blender, and subsequently imported into the ray-tracing platform for channel simulation.
In the simulation parameter settings, the carrier frequency is set to \(3.5\) GHz. The maximum numbers of 
multipath components and reflections are set to \(5\) and \(2\), respectively, to simulate realistic propagation environments.
To effectively characterize the wireless propagation characteristics in 3D space, receivers are deployed along the vertical 
direction with a \(20\) m interval, covering heights from \(1\) m to \(100\) m. At each height level, receivers are uniformly placed 
on the horizontal plane with a spacing of \(2\) m.

\begin{figure}[!t]
    \centering

    \begin{subfigure}{\columnwidth}
        \centering
        \includegraphics[trim=140 90 100 50,width=0.95\columnwidth]{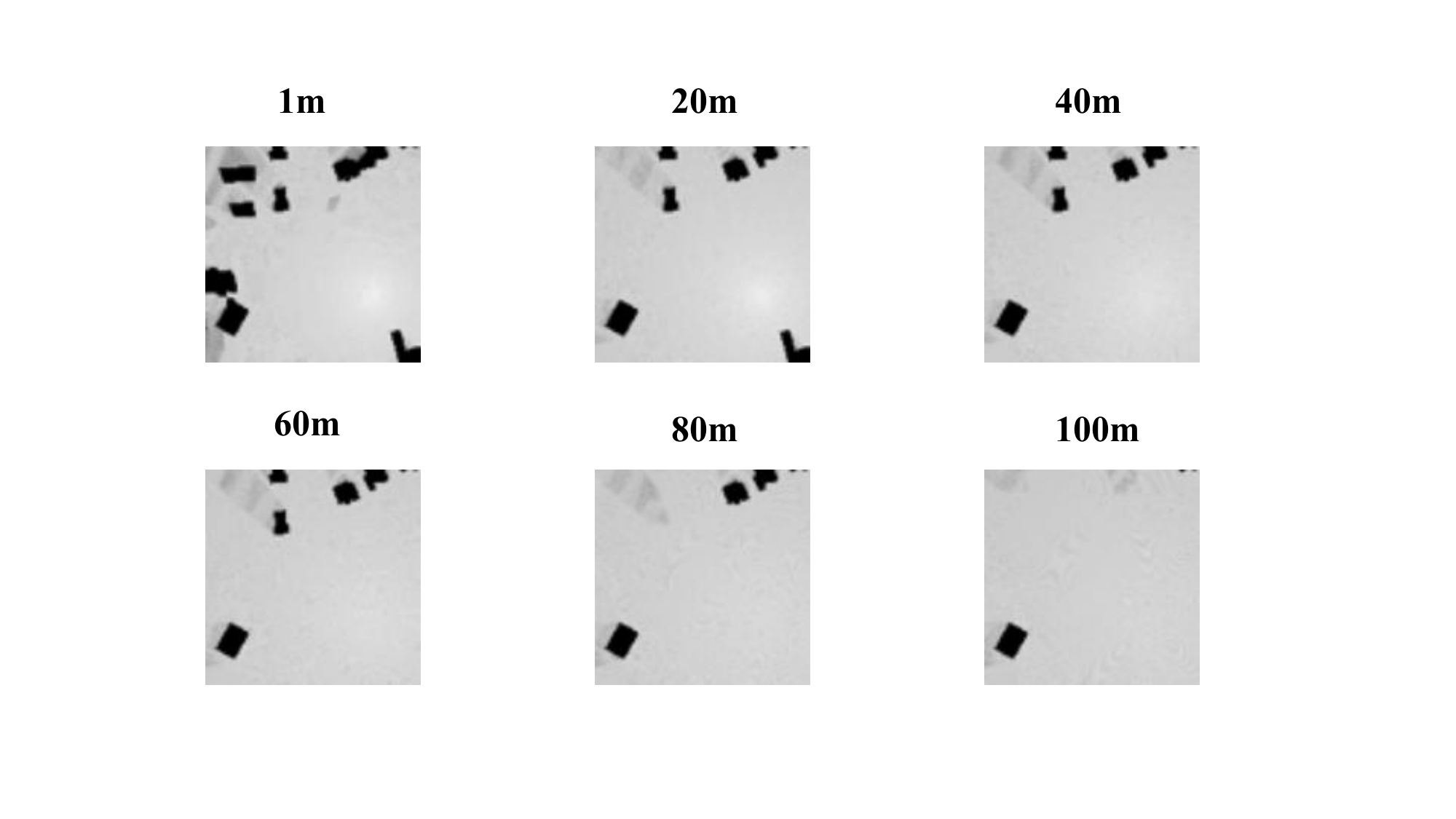}
        \caption{Channel gain maps at different heights.}
        \label{fig:a}
    \end{subfigure}

    \vspace{2mm}

    \begin{subfigure}{\columnwidth}
        \centering
        \includegraphics[
            width=0.95\columnwidth,
            trim=140 80 100 50,
            clip
        ]{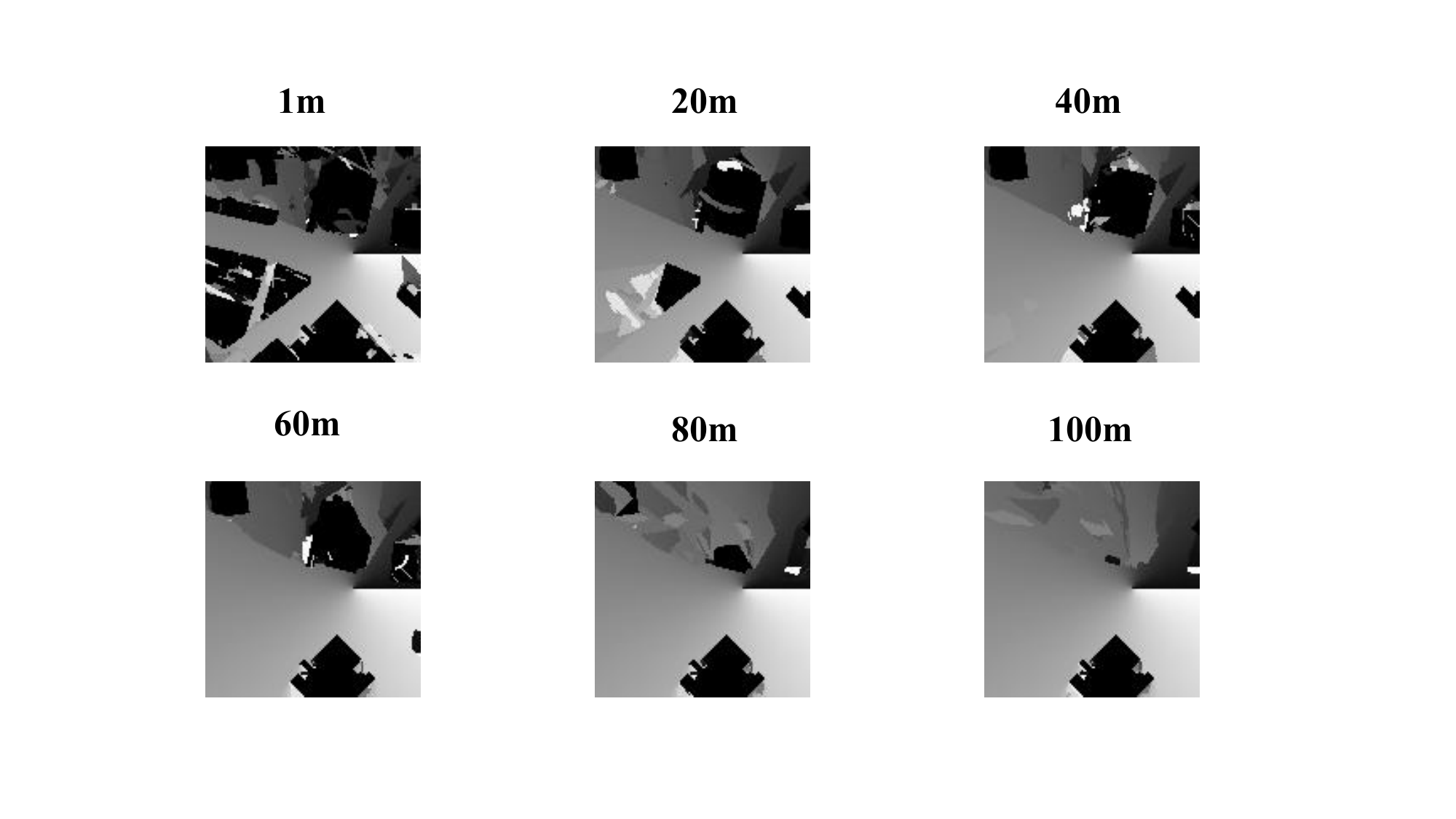}
        \caption{AoA maps at different heights}
        \label{fig:b}
    \end{subfigure}

    \caption{Examples of CKM at different heights in the 3D CKM dataset}
    \label{fig:6}
\end{figure}

After deploying the base station and receivers and configuring the simulation parameters, ray-tracing techniques are employed to 
obtain the channel knowledge data corresponding to each receiver location. To facilitate the training of subsequent AI models, 
the channel knowledge data are linearly normalized and mapped into the range of \([0, 255]\) to obtain grayscale images.
The constructed 3D CKM dataset mainly includes channel gain maps, AoA maps, etc., as shown in Fig.~\ref{fig:6}.

\subsection{Training Details and Baseline Methods}

Two slice partitioning strategies are employed to construct training samples. The first strategy forms slice blocks 
by selecting CKM slices from adjacent altitudes, while the second strategy adopts skip-based sampling with a fixed interval 
of one slice height to select slices. The corresponding PE values for the two strategies are set to \(1\) and \(2\), respectively. Each slice block contains three CKM slices from different heights. 
For AoA maps construction, the angular values are represented by their corresponding sine values rather than being directly used as network inputs. 
This transformation maps the angular values into a bounded continuous range and alleviates the numerical discontinuity at the angular boundaries, 
thereby facilitating the learning and reconstruction of AoA maps. 
The model is optimized using the AdamW optimizer, with the learning rate set in the range of \(1 \times 10^{-6}\) to \(4 \times 10^{-4}\).

To validate the effectiveness of the proposed method, traditional interpolation methods and deep learning-based methods are 
selected as comparison baselines. The traditional methods include 3D Kriging interpolation and IDW interpolation. 
The deep learning methods include supervised learning approaches based on 3D U-Net, which is trained with sparse observations as inputs and complete 
CKMs as supervision labels. In addition, generative reconstruction methods based on a 3D diffusion model and a height-conditioned 
2D diffusion model are also included. All baseline methods are trained and evaluated under the same dataset to ensure a fair comparison.

In the 3D diffusion model, the complete 3D CKM is directly fed into the 3D U-Net for denoising training, enabling the model to learn the prior 
distribution of channel characteristics in 3D space. For the 2D diffusion model, 2D CKM slices at different heights are modeled independently, 
and the corresponding height information is introduced as conditional inputs to the 2D U-Net to guide the denoising process.
To ensure a fair comparison, the supervised learning method adopts the same U-Net architecture as the 3D diffusion model. 
Meanwhile, the proposed method and the 2D diffusion model also employ the same network architecture, 
with differences only in the input channel dimensions and the conditional embedding schemes.

\subsection{Evaluation Metrics}
To comprehensively evaluate the performance of different methods in 3D CKM reconstruction, we adopt various evaluation metrics for analysis, 
including pixel-level root mean square error (RMSE), normalized mean square error (NMSE), 
peak signal-to-noise ratio (PSNR), and structural similarity index measurement (SSIM).

\vspace{2mm}
\textit{1) Pixel-level RMSE and NMSE}

\vspace{2mm}
Pixel-level RMSE and NMSE are used to evaluate the numerical accuracy of CKM construction. 
The reconstructed CKM is first transformed back to the original \([0, 255]\) pixel domain, 
and then the RMSE is calculated as follows
\begin{equation}
\mathrm{RMSE}^{(m)}
=
\sqrt{
\frac{1}{LW}
\sum_{i=1}^{L}
\sum_{j=1}^{W}
\left(x_{i,j}^{(m)}-\hat{x}_{i,j}^{(m)}\right)^2
},
\end{equation}
where $\mathrm{RMSE}^{(m)}$ denotes the pixel-level RMSE of the $m$-th CKM sample. 
$x_{ij}^{(m)}$ and $\hat{x}_{ij}^{(m)}$ denote the ground-truth and reconstructed 
pixel values at position $(i,j)$ of the $m$-th CKM sample, respectively. 
The final RMSE is obtained by averaging over all $M$ test images
\begin{equation}
\mathrm{RMSE}
=
\frac{1}{M}
\sum_{m=1}^{M}
\mathrm{RMSE}^{(m)}.
\end{equation}

NMSE measures the reconstruction error normalized by the energy of the ground-truth CKM and is expressed as
\begin{equation}
\mathrm{NMSE}
=
\frac{1}{M}
\sum_{m=1}^{M}
\frac{
\sum_{i=1}^{L}\sum_{j=1}^{W}
\left(x_{i,j}^{(m)}-\hat{x}_{i,j}^{(m)}\right)^2
}
{
\sum_{i=1}^{L}\sum_{j=1}^{W}
\left(x_{i,j}^{(m)}\right)^2
}.
\end{equation}

\vspace{2mm}
\textit{2) PSNR}

\vspace{2mm}
PSNR evaluates the fidelity of the reconstructed CKM by measuring the ratio between 
the maximum pixel value and the reconstruction error. It is a logarithmic metric expressed in decibels (dB), with higher values indicating smaller reconstruction errors and better reconstruction quality. 
It is calculated as

\begin{equation}
\mathrm{PSNR}
=
\frac{1}{M}
\sum_{m=1}^{M}
10\log_{10}
\left(
\frac{255^2}
{\frac{1}{LW}
\sum_{i=1}^{L}\sum_{j=1}^{W}
(x_{i,j}^{(m)}-\hat{x}_{i,j}^{(m)})^2}
\right).
\end{equation}

\vspace{2mm}
\textit{3) SSIM}

\vspace{2mm}
SSIM is adopted to evaluate the structural consistency 
between reconstructed CKMs and ground-truth CKMs. 
Unlike pixel-wise error metrics, SSIM evaluates the similarity between two images from a perceptual 
perspective by jointly considering their luminance, contrast, and structural information. 
Therefore, it can better reflect whether the reconstructed CKM preserves the spatial structures and 
local patterns of the ground-truth CKM.
The value of SSIM ranges from -1 to 1, where a higher SSIM value indicates better 
preservation of spatial structures. It is defined as

\begin{equation}
\begin{aligned}
\mathrm{SSIM}^{(m)}
={}&
\frac{2\mu_{\mathbf{x}^{(m)}}\mu_{\hat{\mathbf{x}}^{(m)}}+C_1}
{(\mu_{\mathbf{x}^{(m)}})^2+
 (\mu_{\hat{\mathbf{x}}^{(m)}})^2+C_1}
\\
&\times
\frac{2\sigma_{\mathbf{x}^{(m)}\hat{\mathbf{x}}^{(m)}}+C_2}
{(\sigma_{\mathbf{x}^{(m)}})^2+
 (\sigma_{\hat{\mathbf{x}}^{(m)}})^2+C_2}.
\end{aligned}
\end{equation}
where $\mu_{\mathbf{x}^{(m)}}$ and $\mu_{\hat{\mathbf{x}}^{(m)}}$ denote the mean values of the ground-truth and reconstructed CKMs, respectively. 
$\sigma_{\mathbf{x}^{(m)}}$ and $\sigma_{\hat{\mathbf{x}}^{(m)}}$ characterize their variances, while $\sigma_{\mathbf{x}^{(m)}\hat{\mathbf{x}}^{(m)}}$ measures the covariance between the two CKMs. 
$C_1$ and $C_2$ are small constants used to ensure numerical stability. The SSIM over the entire test dataset is computed as
\begin{equation}
\mathrm{SSIM}
=
\frac{1}{M}
\sum_{m=1}^{M}
\mathrm{SSIM}^{(m)}.
\end{equation}

\subsection{Simulation Results}

Table.~\ref{tab1} presents the number of parameters of different deep learning networks.
It can be seen that the supervised learning model and the 3D diffusion model based on the 
3D U-Net require more than twice as many parameters as the proposed 3DCKMDiff and the 2D diffusion model based on 2D U-Net. 
This increase is primarily due to the 3D convolutions in 3D U-Net, which extend the convolutional kernel from 
$s \times s$ to $s \times s \times s$, where \(s\) denotes the kernel size along each spatial dimension.
Consequently, the number of learnable parameters in each convolutional layer increases significantly, 
resulting in a substantial increase in the overall network parameters. 
Moreover, after incorporating incomplete building information through fine-tuning, the number of parameters of 3DCKMDiff only increases to $63.05 $ M, 
indicating that the proposed environmental condition integration strategy introduces negligible additional parameter overhead.

Figs.~\ref{fig:ckm_20m}--\ref{fig:aoa_80m} illustrate the visualization results of different methods for channel gain and AoA maps construction at different altitudes. 
(a) shows the ground-truth CKM, and (b) shows the incomplete CKM used as the model input. 
To simulate sparse observation in practical scenarios, regions with sizes ranging from 
$32 \times 32$ to $120 \times 120$ are randomly masked in the $128 \times 128$ CKM. 
(c) and (d) show the reconstruction results obtained by the traditional interpolation methods, IDW and 3D-Kriging, respectively. 
(e)–(g) present the reconstruction results of the deep learning-based benchmark methods, including 3D U-Net, 3D Diffusion, and 2D Diffusion. 
(h) and (i) show the reconstruction results of the proposed 3DCKMDiff and the model fine-tuned with incomplete environmental maps.

Tables. \ref{tab2} and~\ref{tab3} respectively present 
the performance metrics of different methods for channel gain map and AoA map completion tasks.
It can be seen that, for the channel gain map completion task, the interpolation-based methods achieve 
inferior performance compared with the deep learning-based methods, mainly because they rely primarily 
on local observations and have limited ability to capture complex spatial dependencies. 
The 2D Diffusion model achieves an NMSE of \(0.0097\) and an RMSE of \(10.1346\), outperforming the traditional 
interpolation methods. However, compared with the 3D U-Net and 3D Diffusion models, 
its reconstruction performance is still limited, mainly because CKM slices at different altitudes are modeled independently, 
preventing the model from fully exploiting the correlations across different altitudes.

\begin{table}[t]
\caption{Parameter Comparison of Different Networks}
\label{tab1}
\centering
\begin{tabular}{lc}
\hline
\textbf{Method} & \textbf{Parameters (M)}\\
\hline
3D U-Net & 171.98\\
3D Diffusion & 174.08\\
2D Diffusion & 62.89\\
\textbf{3DCKMDiff} & \textbf{62.90}\\
\textbf{3DCKMDiff with Building Fine-Tuning} & \textbf{63.05}\\
\hline
\end{tabular}
\end{table}

\begin{table*}[!t]
\caption{Performance on 3D Channel Gain Map Construction}
\label{tab2}
\centering
\small
\setlength{\tabcolsep}{3pt}
\renewcommand{\arraystretch}{1.2}

\begin{tabular}{|c|c|c|c|c|}
\hline
\textbf{Method} 
& $\mathrm{NMSE}\downarrow$
& $\mathrm{RMSE}_{\mathrm{pixel}}\downarrow$
& $\mathrm{PSNR}\uparrow$
& $\mathrm{SSIM}\uparrow$ \\
\hline

IDW 
& 0.0167 
& 14.1346 
& 32.47
& 0.9018 \\
\hline

3D-Kriging 
& 0.0191 
& 16.3653
& 27.99
& 0.8832 \\
\hline

3D U-Net 
& 0.0074
& 9.0541  
& 33.30 
& 0.9426 \\
\hline

2D Diffusion 
& 0.0097
& 10.1346 
& 34.31 
& 0.9275 \\
\hline

3D Diffusion 
& 0.0033 
& 5.5645
& 39.54 
& 0.9561\\
\hline

\textbf{3DCKMDiff (Ours)} 
& \textbf{0.0040} 
& \textbf{6.0278} 
& \textbf{39.19} 
& \textbf{0.9537} \\
\hline

\textbf{3DCKMDiff with Building FT (Ours)} 
& \textbf{0.0034} 
& \textbf{5.5846} 
& \textbf{39.72} 
& \textbf{0.9566} \\
\hline

\end{tabular}
\end{table*}

\begin{table*}[!t]
\caption{Performance on 3D AoA Map Construction}
\label{tab3}
\centering
\small
\setlength{\tabcolsep}{3pt}
\renewcommand{\arraystretch}{1.2}

\begin{tabular}{|c|c|c|c|c|}
\hline
\textbf{Method} 
& $\mathrm{NMSE}\downarrow$
& $\mathrm{RMSE}_{\mathrm{pixel}}\downarrow$
& $\mathrm{PSNR}\uparrow$
& $\mathrm{SSIM}\uparrow$ \\
\hline

IDW 
& 0.0113 
& 11.6803 
& 33.94
& 0.9245 \\
\hline

3D-Kriging 
& 0.0170 
& 15.9963
& 28.18
& 0.9108 \\
\hline

3D U-Net 
& 0.0081
& 8.0315  
& 31.49 
& 0.9339 \\
\hline

2D Diffusion 
& 0.0084
& 8.3123
& 38.40 
& 0.9379 \\
\hline

3D Diffusion 
& 0.0019 
& 4.4282
& 42.00  
& 0.9808 \\
\hline

\textbf{3DCKMDiff (Ours)} 
& \textbf{0.0035} 
& \textbf{5.5254} 
& \textbf{41.01} 
& \textbf{0.9714} \\
\hline

\textbf{3DCKMDiff with Building FT (Ours)} 
& \textbf{0.0021} 
& \textbf{4.5527} 
& \textbf{41.67} 
& \textbf{0.9802} \\
\hline

\end{tabular}
\end{table*}

In comparison, the proposed method achieves reconstruction performance comparable to that of the 3D Diffusion model, 
achieving \(6.0278\), \(0.0040\), \(39.19\) dB, and \(0.9537\) for RMSE, NMSE, PSNR, and SSIM, respectively.
In addition, compared with the 2D diffusion model, which independently models CKM slices at different altitudes, the proposed method achieves lower RMSE and NMSE, as well as higher PSNR and SSIM.
These results demonstrate that the proposed model, with the slice strategy and positional encoding, can effectively capture the spatial correlations across different heights, 
thereby improving the construction performance of the 3D CKM. 
Furthermore, after fine-tuning with incomplete building information, the proposed method further improves its reconstruction performance, with an NMSE of \(0.0034\) and an RMSE of \(5.5846\), 
while the PSNR increases to \(39.72\) dB, surpassing that of the 3D Diffusion model. 
This improvement indicates that incomplete building information can provide useful environmental prior constraints, 
enabling the model to better learn wireless environment prior knowledge and further improve 3D CKM construction accuracy.

As shown in Table.~\ref{tab3}, 3DCKMDiff also demonstrates reconstruction performance close to that of the 3D models and significantly outperforms the other baseline approaches in the AoA map completion task. 
Specifically, it achieves an NMSE of \(0.0035\), an RMSE of \(5.5254\), a PSNR of \(41.01\) dB, and an SSIM of \(0.9714\). 

In summary, 3DCKMDiff demonstrates strong construction performance in both channel gain map and AoA map completion tasks. 
The above results indicate that the proposed method can not only recover the numerical information, but also
preserve the structure and details of the CKM. 
The proposed method effectively learns the prior of the 3D wireless environment while reducing the number of network parameters, 
thereby achieving accurate 3D CKM reconstruction.

{
\setlength{\dblfloatsep}{0pt}

  \begin{figure*}[!t]
      \centering
      \setlength{\tabcolsep}{2pt}

      \begin{tabular}{c c c c c c c c c}


      \includegraphics[width=0.105\textwidth]{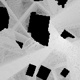}
      &
      \includegraphics[width=0.105\textwidth]{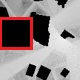}
      &
      \includegraphics[width=0.105\textwidth]{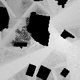}
      &
      \includegraphics[width=0.105\textwidth]{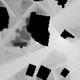}
      &
      \includegraphics[width=0.105\textwidth]{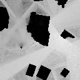}
      &
      \includegraphics[width=0.105\textwidth]{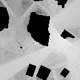}
      &
      \includegraphics[width=0.105\textwidth]{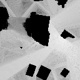}
      &
      \includegraphics[width=0.105\textwidth]{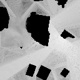}
      &
      \includegraphics[width=0.105\textwidth]{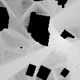}
      \\[2mm]


      \makebox[0.105\textwidth][c]{%
          \raisebox{15pt}{\scriptsize (a) Ground Truth}
      }
      &
      \makebox[0.105\textwidth][c]{%
          \raisebox{15pt}{\scriptsize (b) Incomplete CKM}
      }
      &
      \makebox[0.105\textwidth][c]{%
          \raisebox{15pt}{\scriptsize (c) IDW}
      }
      &
      \makebox[0.105\textwidth][c]{%
          \raisebox{15pt}{\scriptsize (d) 3D-Kriging}
      }
      &
      \makebox[0.105\textwidth][c]{%
          \raisebox{15pt}{\scriptsize (e) 3D U-Net}
      }
      &
      \makebox[0.105\textwidth][c]{%
          \raisebox{15pt}{\scriptsize (f) 3D Diffusion}
      }
      &
      \makebox[0.105\textwidth][c]{%
          \raisebox{15pt}{\scriptsize (g) 2D Diffusion}
      }
      &
      \makebox[0.105\textwidth][c]{%
          \raisebox{15pt}{\scriptsize (h) 3DCKMDiff}
      }
      &
      \makebox[0.105\textwidth][c]{%
          \scriptsize
          \shortstack{
              (i) 3DCKMDiff\\[-1pt]
              with\\[-1pt]
              Building FT
          }
      }

      \end{tabular}
      \setlength{\abovecaptionskip}{0pt}
      \caption{Visualization results of different methods for channel gain map completion at 20 m. 
    }

      \label{fig:ckm_20m}
  \end{figure*}

  \begin{figure*}[!t]
  \centering
  \setlength{\tabcolsep}{2pt}

  \begin{tabular}{c c c c c c c c c}


  \includegraphics[width=0.105\textwidth]{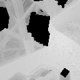}
  &
  \includegraphics[width=0.105\textwidth]{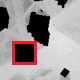}
  &
  \includegraphics[width=0.105\textwidth]{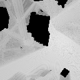}
  &
  \includegraphics[width=0.105\textwidth]{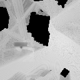}
  &
  \includegraphics[width=0.105\textwidth]{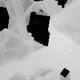}
  &
  \includegraphics[width=0.105\textwidth]{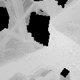}
  &
  \includegraphics[width=0.105\textwidth]{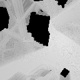}
  &
  \includegraphics[width=0.105\textwidth]{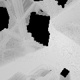}
  &
  \includegraphics[width=0.105\textwidth]{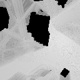}
  \\[2mm]


  \makebox[0.105\textwidth][c]{%
      \raisebox{15pt}{\scriptsize (a) Ground Truth}
  }
  &
  \makebox[0.105\textwidth][c]{%
      \raisebox{15pt}{\scriptsize (b) Incomplete CKM}
  }
  &
  \makebox[0.105\textwidth][c]{%
      \raisebox{15pt}{\scriptsize (c) IDW}
  }
  &
  \makebox[0.105\textwidth][c]{%
      \raisebox{15pt}{\scriptsize (d) 3D-Kriging}
  }
  &
  \makebox[0.105\textwidth][c]{%
      \raisebox{15pt}{\scriptsize (e) 3D U-Net}
  }
  &
  \makebox[0.105\textwidth][c]{%
      \raisebox{15pt}{\scriptsize (f) 3D Diffusion}
  }
  &
  \makebox[0.105\textwidth][c]{%
      \raisebox{15pt}{\scriptsize (g) 2D Diffusion}
  }
  &
  \makebox[0.105\textwidth][c]{%
      \raisebox{15pt}{\scriptsize (h) 3DCKMDiff}
  }
  &
  \makebox[0.105\textwidth][c]{%
      \scriptsize
      \shortstack{
          (i) 3DCKMDiff\\[-1pt]
          with\\[-1pt]
          Building FT
      }
  }

  \end{tabular}
  \setlength{\abovecaptionskip}{0pt}
  \caption{Visualization results of different methods for channel gain map completion at 40 m. 
  }

  \label{fig:ckm_40m}
  \end{figure*}

  \begin{figure*}[!t]
  \centering
  \setlength{\tabcolsep}{2pt}

  \begin{tabular}{c c c c c c c c c}


  \includegraphics[width=0.105\textwidth]{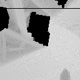}
  &
  \includegraphics[width=0.105\textwidth]{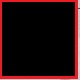}
  &
  \includegraphics[width=0.105\textwidth]{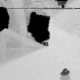}
  &
  \includegraphics[width=0.105\textwidth]{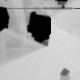}
  &
  \includegraphics[width=0.105\textwidth]{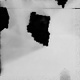}
  &
  \includegraphics[width=0.105\textwidth]{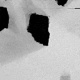}
  &
  \includegraphics[width=0.105\textwidth]{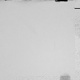}
  &
  \includegraphics[width=0.105\textwidth]{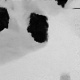}
  &
  \includegraphics[width=0.105\textwidth]{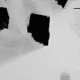}
  \\[2mm]


  \makebox[0.105\textwidth][c]{%
      \raisebox{15pt}{\scriptsize (a) Ground Truth}
  }
  &
  \makebox[0.105\textwidth][c]{%
      \raisebox{15pt}{\scriptsize (b) Incomplete CKM}
  }
  &
  \makebox[0.105\textwidth][c]{%
      \raisebox{15pt}{\scriptsize (c) IDW}
  }
  &
  \makebox[0.105\textwidth][c]{%
      \raisebox{15pt}{\scriptsize (d) 3D-Kriging}
  }
  &
  \makebox[0.105\textwidth][c]{%
      \raisebox{15pt}{\scriptsize (e) 3D U-Net}
  }
  &
  \makebox[0.105\textwidth][c]{%
      \raisebox{15pt}{\scriptsize (f) 3D Diffusion}
  }
  &
  \makebox[0.105\textwidth][c]{%
      \raisebox{15pt}{\scriptsize (g) 2D Diffusion}
  }
  &
  \makebox[0.105\textwidth][c]{%
      \raisebox{15pt}{\scriptsize (h) 3DCKMDiff}
  }
  &
  \makebox[0.105\textwidth][c]{%
      \scriptsize
      \shortstack{
          (i) 3DCKMDiff\\[-1pt]
          with\\[-1pt]
          Building FT
      }
  }

  \end{tabular}
  \setlength{\abovecaptionskip}{0pt}
  \caption{Visualization results of different methods for channel gain map completion at 80 m. 
  }

  \label{fig:ckm_80m}
  \end{figure*}

  \begin{figure*}[!t]
      \centering
      \setlength{\tabcolsep}{2pt}

      \begin{tabular}{c c c c c c c c c}


      \includegraphics[width=0.105\textwidth]{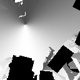}
      &
      \includegraphics[width=0.105\textwidth]{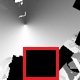}
      &
      \includegraphics[width=0.105\textwidth]{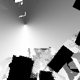}
      &
      \includegraphics[width=0.105\textwidth]{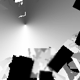}
      &
      \includegraphics[width=0.105\textwidth]{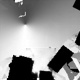}
      &
      \includegraphics[width=0.105\textwidth]{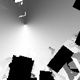}
      &
      \includegraphics[width=0.105\textwidth]{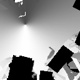}
      &
      \includegraphics[width=0.105\textwidth]{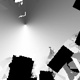}
      &
      \includegraphics[width=0.105\textwidth]{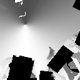}
      \\[2mm]


      \makebox[0.105\textwidth][c]{%
          \raisebox{15pt}{\scriptsize (a) Ground Truth}
      }
      &
      \makebox[0.105\textwidth][c]{%
          \raisebox{15pt}{\scriptsize (b) Incomplete CKM}
      }
      &
      \makebox[0.105\textwidth][c]{%
          \raisebox{15pt}{\scriptsize (c) IDW}
      }
      &
      \makebox[0.105\textwidth][c]{%
          \raisebox{15pt}{\scriptsize (d) 3D-Kriging}
      }
      &
      \makebox[0.105\textwidth][c]{%
          \raisebox{15pt}{\scriptsize (e) 3D U-Net}
      }
      &
      \makebox[0.105\textwidth][c]{%
          \raisebox{15pt}{\scriptsize (f) 3D Diffusion}
      }
      &
      \makebox[0.105\textwidth][c]{%
          \raisebox{15pt}{\scriptsize (g) 2D Diffusion}
      }
      &
      \makebox[0.105\textwidth][c]{%
          \raisebox{15pt}{\scriptsize (h) 3DCKMDiff}
      }
      &
      \makebox[0.105\textwidth][c]{%
          \scriptsize
          \shortstack{
              (i) 3DCKMDiff\\[-1pt]
              with\\[-1pt]
              Building FT
          }
      }

      \end{tabular}
      \setlength{\abovecaptionskip}{1pt}
      \caption{Visualization results of different methods for AoA completion at 20 m. 
    }

      \label{fig:aoa_20m}
  \end{figure*}

  \begin{figure*}[!t]
  \centering
  \setlength{\tabcolsep}{2pt}

  \begin{tabular}{c c c c c c c c c}


  \includegraphics[width=0.105\textwidth]{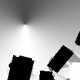}
  &
  \includegraphics[width=0.105\textwidth]{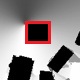}
  &
  \includegraphics[width=0.105\textwidth]{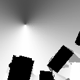}
  &
  \includegraphics[width=0.105\textwidth]{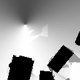}
  &
  \includegraphics[width=0.105\textwidth]{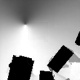}
  &
  \includegraphics[width=0.105\textwidth]{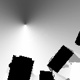}
  &
  \includegraphics[width=0.105\textwidth]{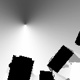}
  &
  \includegraphics[width=0.105\textwidth]{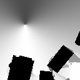}
  &
  \includegraphics[width=0.105\textwidth]{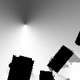}
  \\[2mm]


  \makebox[0.105\textwidth][c]{%
      \raisebox{15pt}{\scriptsize (a) Ground Truth}
  }
  &
  \makebox[0.105\textwidth][c]{%
      \raisebox{15pt}{\scriptsize (b) Incomplete CKM}
  }
  &
  \makebox[0.105\textwidth][c]{%
      \raisebox{15pt}{\scriptsize (c) IDW}
  }
  &
  \makebox[0.105\textwidth][c]{%
      \raisebox{15pt}{\scriptsize (d) 3D-Kriging}
  }
  &
  \makebox[0.105\textwidth][c]{%
      \raisebox{15pt}{\scriptsize (e) 3D U-Net}
  }
  &
  \makebox[0.105\textwidth][c]{%
      \raisebox{15pt}{\scriptsize (f) 3D Diffusion}
  }
  &
  \makebox[0.105\textwidth][c]{%
      \raisebox{15pt}{\scriptsize (g) 2D Diffusion}
  }
  &
  \makebox[0.105\textwidth][c]{%
      \raisebox{15pt}{\scriptsize (h) 3DCKMDiff}
  }
  &
  \makebox[0.105\textwidth][c]{%
      \scriptsize
      \shortstack{
          (i) 3DCKMDiff\\[-1pt]
          with\\[-1pt]
          Building FT
      }
  }

  \end{tabular}
  \setlength{\abovecaptionskip}{0pt}
  \caption{Visualization results of different methods for AoA completion at 40 m. 
  }

  \label{fig:aoa_40m}
  \end{figure*}

  \begin{figure*}[!t]
  \centering
  \setlength{\tabcolsep}{2pt}

  \begin{tabular}{c c c c c c c c c}


  \includegraphics[width=0.105\textwidth]{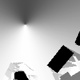}
  &
  \includegraphics[width=0.105\textwidth]{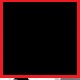}
  &
  \includegraphics[width=0.105\textwidth]{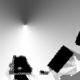}
  &
  \includegraphics[width=0.105\textwidth]{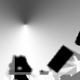}
  &
  \includegraphics[width=0.105\textwidth]{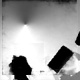}
  &
  \includegraphics[width=0.105\textwidth]{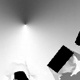}
  &
  \includegraphics[width=0.105\textwidth]{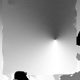}
  &
  \includegraphics[width=0.105\textwidth]{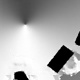}
  &
  \includegraphics[width=0.105\textwidth]{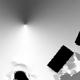}
  \\[2mm]


  \makebox[0.105\textwidth][c]{%
      \raisebox{15pt}{\scriptsize (a) Ground Truth}
  }
  &
  \makebox[0.105\textwidth][c]{%
      \raisebox{15pt}{\scriptsize (b) Incomplete CKM}
  }
  &
  \makebox[0.105\textwidth][c]{%
      \raisebox{15pt}{\scriptsize (c) IDW}
  }
  &
  \makebox[0.105\textwidth][c]{%
      \raisebox{15pt}{\scriptsize (d) 3D-Kriging}
  }
  &
  \makebox[0.105\textwidth][c]{%
      \raisebox{15pt}{\scriptsize (e) 3D U-Net}
  }
  &
  \makebox[0.105\textwidth][c]{%
      \raisebox{15pt}{\scriptsize (f) 3D Diffusion}
  }
  &
  \makebox[0.105\textwidth][c]{%
      \raisebox{15pt}{\scriptsize (g) 2D Diffusion}
  }
  &
  \makebox[0.105\textwidth][c]{%
      \raisebox{15pt}{\scriptsize (h) 3DCKMDiff}
  }
  &
  \makebox[0.105\textwidth][c]{%
      \scriptsize
      \shortstack{
          (i) 3DCKMDiff\\[-1pt]
          with\\[-1pt]
          Building FT
      }
  }

  \end{tabular}
  \setlength{\abovecaptionskip}{0pt}
  \caption{Visualization results of different methods for AoA completion at 80 m. 
  }

  \label{fig:aoa_80m}
  \end{figure*}

}

\section{Conclusion}
In this paper, we propose 3DCKMDiff, a 3D CKM construction method based on the 2D diffusion model. 
By employing diverse slicing strategies, the 3D CKM is partitioned into multiple slice blocks. 
The proposed method further introduces positional encoding to enable the model to learn 3D channel 
priors while maintaining the 2D network architecture. 
Furthermore, we utilize incomplete physical environment maps as conditional information through 
the fine-tuning strategy, allowing the model to incorporate environmental priors without retraining 
the entire model. Simulation results demonstrate that the proposed method achieves excellent 
reconstruction performance in both channel gain map and AoA map reconstruction tasks. 
It achieves performance comparable to or even better than that of the 3D diffusion model while significantly reducing the number of model parameters.

\end{document}